\documentclass{article}

\usepackage[dblblindworkshop, final]{neurips_2026}
\workshoptitle{Long Context Foundation Models (LCFM)}

\usepackage[utf8]{inputenc} % allow utf-8 input
\usepackage[T1]{fontenc}    % use 8-bit T1 fonts
\usepackage{hyperref}       % hyperlinks
\usepackage{url}            % simple URL typesetting
\usepackage{booktabs}       % professional-quality tables
\usepackage{amsfonts}       % blackboard math symbols
\usepackage{nicefrac}       % compact symbols for 1/2, etc.
\usepackage{microtype}      % microtypography
\usepackage{xcolor}         % colors
\usepackage{algorithm}
\usepackage{multirow}
\usepackage{enumitem}
\usepackage{caption}
\usepackage{subcaption}
\usepackage{amsmath}
\usepackage{algpseudocode}
\usepackage{tabularx}
\usepackage{booktabs}
\usepackage[normalem]{ulem}
\usepackage{tcolorbox}
\usepackage{fancyvrb}
\usepackage{fvextra} 
\tcbuselibrary{breakable}
\usepackage{footmisc}

\usepackage{amsmath,amssymb,amsthm}
\usepackage{mathtools}
\usepackage{bm}
 
\newtheorem{definition}{Definition}
\newtheorem{assumption}{Assumption}
\newtheorem{theorem}{Theorem}

\newtheorem{lemma}{Lemma}
\newtheorem{remark}{Remark}

\title{AudioLoop: Program-Guided Iterative Reasoning Over Long-Form Speech}

\author{%
  Akhil Pothanapalli$^{1}$\thanks{Equal contribution.} \quad
  Shuubham Ojha$^{1,2}$\footnotemark[1] \quad
  Harshit Rajgarhia$^{1}$\footnotemark[1] \\
  Asif Shaik$^{1}$ \quad
  Rachuri Lokesh$^{1}$ \quad
  Abhishek Mukherji$^{1}$ \\[4pt]
  \textnormal{$^{1}$Centific Global Solutions Inc.} \qquad
  \textnormal{$^{2}$University of Maryland, College Park} \\[2pt]
  \textnormal{\texttt{akhil.p@centific.com}} \quad
  \textnormal{\texttt{sojha1@umd.edu}} \quad
  \textnormal{\texttt{harshit.rajgarhia@centific.com}} \\
}

\begin{document}

\maketitle
 
\begin{abstract}

Current audio-language models (ALMs) degrade on long-form speech even when recordings nominally fit their context windows. We introduce \textsc{AudioLoop}, a task-conditioned, program-guided framework in which a root language model writes code to segment a recording, invoke localized audio or text sub-models, and accumulate evidence in a persistent execution environment. Across multi-hop debate question answering, contradiction detection, prosody trajectory estimation, and open-domain speech question answering, we compare memory persistence, segmentation strategy, and input modality. Persistent and context-aware configurations outperform stateless uniform processing, and direct audio reasoning is most valuable when the task depends on prosody rather than lexical content. Compared with single-pass full-context inference, structured iterative processing is competitive on multi-hop reasoning and substantially stronger on prosody trajectory estimation and contradiction detection, while exposing localization and evidence aggregation as controllable interfaces. We additionally release IQ2-QA, 39 multi-hop questions annotated over existing Intelligence Squared debate recordings. These results position external memory and audio tools as a practical interface for long-context speech reasoning; extending the framework to reusable memory and open-ended queries is the natural next step.

\end{abstract}
 
%% ============================================================================
\section{Introduction}
\label{sec:intro}
%% ============================================================================

Large audio-language models (ALMs) such as Gemini~\cite{gemini2024}, Qwen-Audio~\cite{qwenaudio2024}, and SALMONN~\cite{tang2024salmonn} support zero-shot audio understanding, but remain constrained by fixed context windows and \emph{context rot}: retrieval and reasoning degrade as inputs grow~\cite{liu2024longcontext, kamradt2023needle, levy-etal-2024-task}. Long recordings are especially demanding because compressed speech still produces large token sequences~\cite{defossez2022encodec, radford2023whisper}, while tasks such as debate analysis and interview QA require evidence from distant moments.

% \textcolor{red}{However, many real-world audio tasks require retrieving and combining information from different parts of a long recording, which is difficult to achieve with a single-pass model. For instance, Multi-hop reasoning over debates requires linking claims separated by long temporal gaps; prosody detection requires consistent, segment-level analysis of acoustic cues such as pitch and intensity; and open-domain question answering over long interviews requires localizing short, relevant spans within large recordings.}

To address this limitation, \textsc{AudioLoop} uses a root LLM to compose executable code that accesses a recording through audio primitives, invokes sub-models on selected segments, and accumulates task-relevant evidence. The system is \emph{task-conditioned}: because the task is known before processing, the root model can plan its traversal and retain only the evidence that matters, which is what makes selective processing of multi-hour audio tractable. Generalizing this memory so that it also answers arbitrary follow-up questions is a direction we outline as future work. Audio requires primitives for temporal slicing, diarization~\cite{bredin2023pyannote}, voice activity detection, transcription, and direct acoustic queries; unlike text, it also contains prosody and speaker cues that transcription can discard.

A central design question is how evidence is propagated across segments. We compare \emph{stateless} and \emph{memory-augmented} processing, uniform and context-aware segmentation, and text and audio sub-model calls. Our contributions are:
% \begin{itemize}
% \item We propose a program-guided framework for iterative reasoning over long-form audio, enabling scalable analysis beyond the limits of fixed context windows.
% \item We introduce a set of audio primitives that allow the model to segment, search, and query long recordings.
% \item We introduce a five-condition experimental protocol that systematically ablates memory persistence, chunking strategy, and modality (text vs.\ audio), evaluated across four diverse tasks using two root LLMs (Gemini~3~Flash and GPT-5).
% \item We demonstrate that context-aware segmentation combined with persistent memory consistently improves performance over stateless and uniform baselines, and that direct audio reasoning provides measurable gains on prosody-sensitive and reasoning-intensive tasks.
% \item We provide an information-theoretic analysis showing that chunk boundaries which minimize uncertainty about the task answer also minimize cross-boundary mutual information, and that memory-augmented processing provably dominates stateless processing (Appendix~\ref{app:mututal_info_perspective}).
% \end{itemize}

%\begin{itemize}
\begin{itemize}[leftmargin=1.5em,nosep,topsep=1pt]

\item We adapt the program-guided, REPL-based orchestration of Recursive Language Models~\cite{zhang2025rlm} to continuous long-form speech, adding audio primitives for slicing, diarization, voice activity detection, transcription, and localized audio queries, together with persistent external evidence records.
\item We present a system-level comparison of memory, segmentation, and modality choices across four long-horizon tasks and two model stacks, including a full-context single-pass reference point, and identify where each choice helps.
\item We release IQ2-QA, an evaluation resource of 39 model-drafted multi-hop questions over Intelligence Squared debate audio with reference answers framed by debate side.
% \item We find that persistent memory improves over stateless chunk processing, context-aware segmentation improves over uniform segmentation, and direct audio reasoning is most beneficial for tasks where the relevant signal is acoustic or prosodic.
\item We provide an audio primitive toolkit and a preliminary information-theoretic perspective on chunk boundary placement in Appendix~\ref{app:mutual_info_perspective}.
\end{itemize}
 
%% ============================================================================
\section{Related Work}
\label{sec:related}
%% ============================================================================
 
%\paragraph{Audio-Language Models.}
%Early approaches such as AudioPaLM~\cite{rubenstein2023audiopalm} and SpeechGPT~\cite{zhang2023speechgpt} discretize audio into token sequences interleaved with text. More recent systems adopt continuous audio encoders: Qwen-Audio~\cite{qwenaudio2024} uses a Whisper-based encoder with an MLP adapter, while SALMONN~\cite{tang2024salmonn} combines speech and audio encoders via Q-Former. UALM~\cite{ualm2025} extends Qwen2.5-7B with audio I/O via an acoustic encoder and X-Codec RVQ tokens, demonstrating that a pure autoregressive LM can handle understanding and generation without diffusion. Gemini~1.5~\cite{gemini2024} represents the frontier but suffers from lost-in-the-middle effects~\cite{liu2024longcontext}, where information in the middle of long sequences receives systematically less attention than information at the boundaries. All treat audio as contiguous context window input, making them subject to length limitations.

\paragraph{Audio-language models and long-context reasoning.}
AudioPaLM~\cite{rubenstein2023audiopalm}, SpeechGPT~\cite{zhang2023speechgpt}, Qwen-Audio~\cite{qwenaudio2024}, and SALMONN~\cite{tang2024salmonn} process audio within bounded model contexts. Prompting and agent methods such as chain-of-thought~\cite{wei2022cot}, ReAct~\cite{yao2023react}, Reflexion~\cite{shinn2023reflexion}, and Tree of Thoughts~\cite{yao2024tree} improve reasoning but still accumulate inputs and traces in a context window.

\paragraph{Program-guided long-context processing.}
Recursive Language Models (RLMs)~\cite{zhang2025rlm} instead store input in a persistent REPL and let a model navigate it programmatically. \textsc{AudioLoop} adapts this interface to continuous, non-searchable waveforms by adding audio-specific access and segmentation tools.
 
%\paragraph{Audio Benchmarks and Argument Mining.}
%AudioBench~\cite{wu2024audiobench} and LTU~\cite{gong2024listen} evaluate ALMs on clips typically under 30 seconds. IEMOCAP~\cite{busso2008iemocap} provides per-utterance emotion annotations but has not been used for long-form prosody evaluation under recursive frameworks. The CORAAL QA dataset~\cite{coraalqa2024} introduces factual QA pairs over long sociolinguistic interviews from the CORAAL corpus~\cite{coraal2020}, with ground-truth timestamps marking the relevant audio spans, making it ideal for evaluating localization in long audio. The Argument Annotated Essays Corpus (AAE2)~\cite{stab2017aaec} provides support and attack relation annotations over persuasive essays; we repurpose it for audio-domain contradiction detection by synthesizing speech from the essays via TTS. Intelligence Squared debates~\cite{iq2us} provide naturally occurring multi-speaker argumentative audio for multi-hop reasoning. No existing benchmark evaluates audio-language models on long recordings ($>$30\,min) with tasks requiring cross-segment reasoning under controlled chunking and memory ablations.

\paragraph{Audio benchmarks.}
AudioBench~\cite{wu2024audiobench} and LTU~\cite{gong2024listen} emphasize short clips; IEMOCAP~\cite{busso2008iemocap} supplies utterance-level emotion labels, while CORAAL QA~\cite{coraalqa2024} provides timestamped QA over long interviews. We derive AAE-TTS from argumentative essays~\cite{stab2017aaec} and IQ2-QA from multi-speaker debates~\cite{iq2us}.

%\paragraph{LLM-Orchestrated Audio Processing and Long-Form Audio Benchmarks.}
%Concurrent and recent works have explored LLM orchestration for audio tasks
%and constructed long-form audio benchmarks using synthetic data.
%Audio-Agent~\cite{wang2024audioagent} uses GPT-4 to decompose complex
%text conditions into atomic instructions for audio generation, though it
%targets synthesis rather than understanding.
%Audio-Maestro~\cite{lee2025audiomaestro} augments audio-language models
%with external tool calls (e.g., source separation, chord detection) and
%integrates their timestamped outputs into the reasoning process, improving
%accuracy on short-clip benchmarks.
%AudioMarathon~\cite{he2025audiomarathon} introduces a long-context audio
%benchmark with durations up to 300 seconds across speech, sound, and music
%domains.
%SAKURA~\cite{yang2025sakura} evaluates multi-hop reasoning in
%audio-language models using synthetically constructed question-answer pairs
%over speech and audio inputs.
%Our work differs from these in its focus on \emph{controlled ablation}
%of memory, segmentation, and modality within a unified program-guided
%framework operating on recordings an order of magnitude longer
%(30--90 minutes), rather than proposing a new model architecture or
%short-clip benchmark.

\paragraph{Tool use and long-form audio.}
Audio-Agent~\cite{wang2024audioagent} orchestrates tools for generation, and Audio-Maestro~\cite{lee2025audiomaestro} augments ALMs with audio tools. AudioToolAgent~\cite{wijngaard2025audiotoolagent} coordinates audio-language models as tools through a central LLM agent for audio question answering and speech-to-text. These systems target short clips and keep tool outputs in the agent's context; \textsc{AudioLoop} instead keeps the recording and accumulated evidence in an external REPL so that 30--90 minute recordings can be traversed. AudioMarathon~\cite{he2025audiomarathon} and SAKURA~\cite{yang2025sakura} evaluate longer or multi-hop audio. Our contribution is not a new model architecture; it studies a program-guided interface on 30--90 minute recordings.

\begin{figure*}[t]
    \centering
    \includegraphics[width=1\textwidth]{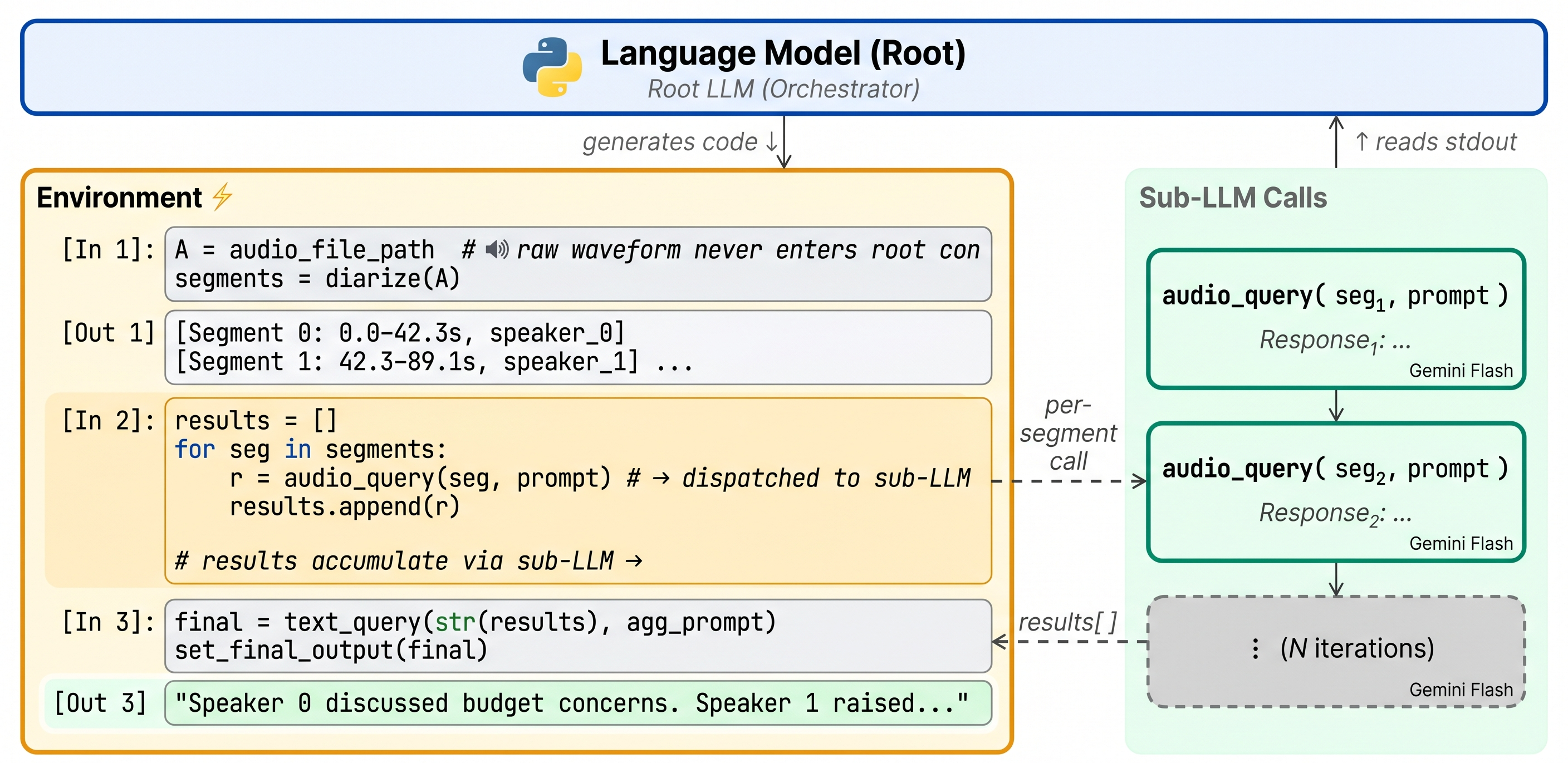}
    \caption{An overview of the AudioLoop framework.}
    \label{fig:fullwidth}
\end{figure*}
 
%% ============================================================================
\section{Methodology}
\label{sec:method}
%% ============================================================================
 
\subsection{Overview and Algorithm}
Our framework has three components: a root LLM, a persistent REPL that stores the recording outside the model context, and audio primitives for segmentation and localized inference. The segmentation rule and sub-call modality are fixed by each experimental condition; at runtime, the root model writes the loop, sub-model prompts, and aggregation code. The REPL executes this code, stores segment-level outputs, and returns consolidated evidence for the final answer.

In memory-augmented configurations, evidence is represented as per-chunk records containing \texttt{chunk\_id}, \texttt{time\_range}, \texttt{speaker/role}, \texttt{summary}, and \texttt{confidence}, together with per-query evidence lists. Records are appended and ranked; the current implementation has no learned retrieval or compression. Stateless configurations expose only the current segment output. Thus the system supports cross-segment evidence accumulation for a known task, but does not build a reusable, task-independent memory.

\begin{algorithm}[t]
\caption{Program-Guided Iterative Audio Reasoning}
\label{alg:pg_audio}
\begin{algorithmic}[1]
\Require Audio file $A$, task prompt $T$, root model $M_{\text{root}}$, sub-model $M_{\text{sub}}$, mode $\in \{\text{stateless}, \text{memory}\}$

\State $s \gets \textsc{InitREPL}(\text{path}(A), \text{duration}(A), \text{sr}(A))$
\State $s \gets \textsc{RegisterPrimitives}(s)$

\State $h \gets [\text{Metadata}(s),\ T]$

\While{True}
    \State $c \gets M_{\text{root}}(h)$ \Comment{Generate executable code}
    \State $(s, \text{stdout}) \gets \textsc{REPLExecute}(M_{\text{sub}}, s, c)$ 

    \If{mode = memory}
        \State $h \gets h \,\Vert\, c \,\Vert\, \text{Metadata}(\text{stdout})$
    \Else
        \State $h \gets [\text{Metadata}(s),\ T,\ c,\ \text{Metadata}(\text{stdout})]$
    \EndIf

    \If{$\textsc{FinalOutputSet}(s)$}
        \State \Return $\textsc{GetFinalOutput}(s)$
    \EndIf
\EndWhile
\end{algorithmic}
\end{algorithm}

\subsection{Audio Primitive Toolkit}
 
\begin{table}[t]
\centering
\small
\caption{Audio primitives exposed in the execution environment. The root model composes these functions through generated Python code to segment, inspect, and query long recordings or transcripts.}
\label{tab:primitives}
\vspace{-0.5em}
\begin{tabular}{@{}lll@{}}
\toprule
\textbf{Primitive} & \textbf{Backend} & \textbf{Purpose} \\
\midrule
\texttt{slice(path, s, e)} & Librosa & Extract time-bounded segment \\
\texttt{diarize(path)} & Pyannote~\cite{bredin2023pyannote} & Speaker turn segmentation \\
\texttt{transcribe(seg)} & Whisper~\cite{radford2023whisper} & ASR with timestamps \\
\texttt{vad\_split(path)} & WebRTC VAD & Silence-based segmentation \\
\texttt{audio\_llm(seg, prompt)} & Gemini 3 Flash & Sub-audio model call \\
\texttt{text\_llm(sen, prompt)} & Gemini 3 Flash & Sub-text model call \\
\texttt{diarize\_and\_transcribe(path)} & Pyannote+Whisper & Attributed turn list \\
\texttt{get\_duration(path)} & Librosa & Get audio duration \\
\bottomrule
\end{tabular}
\end{table}

The execution environment exposes a small set of audio primitives to the root model, summarized in Table~\ref{tab:primitives}. These primitives provide structured access to the recording while keeping the raw waveform outside the root model's context window. The root model composes them through Python code: it can slice time intervals, segment the recording, identify speaker turns, transcribe local regions, and dispatch audio-language queries to a sub-model.

The primitives provide temporal access through \texttt{slice}, structural access through \texttt{diarize}, \texttt{vad\_split}, and \texttt{diarize\_and\_transcribe}, and localized inference through \texttt{audio\_llm} and \texttt{text\_llm}. These names match the prompt API in Appendix~\ref{app:prompts}.

\subsection{Chunking Strategies and Memory}

A central design axis in long-form audio processing is how the input is partitioned into segments and how information is propagated across them. We study this along two dimensions: \emph{segmentation strategy} and \emph{state persistence}.

\paragraph{Segmentation Strategy.}
We consider two approaches for partitioning long audio recordings into segments:
%\begin{itemize}
\begin{itemize}[leftmargin=1.5em,nosep,topsep=1pt]

\item \textbf{Uniform segmentation} divides the input into fixed-duration chunks (e.g., 60-second intervals) regardless of structure, and may split sentences, speaker turns, or arguments.

\item \textbf{Context-aware segmentation} aligns boundaries with the structure of the data: speaker turns from diarization, silences from voice activity detection (VAD), dataset-provided utterance annotations, or sentence boundaries for text conditions.
\end{itemize}

\paragraph{State Persistence.}
We consider whether intermediate information is retained across segments:
%\begin{itemize}
\begin{itemize}[leftmargin=1.5em,nosep,topsep=1pt]

\item \textbf{Stateless processing} treats each segment independently, which prevents cross-segment reasoning.

\item \textbf{Memory-augmented processing} preserves evidence extracted from earlier segments so that it can be aggregated across the recording.
\end{itemize}

State persistence is implemented through prompt design and code, and it takes two forms (Appendix~\ref{app:prompts}). In C1, the most recent evidence records (the last five per query) are inserted into the prompt for each subsequent chunk, so later sub-model calls condition on earlier evidence (\emph{carry-forward} memory). In C2 and C3, batches of 25 speaker turns are processed in parallel, and their evidence records are merged and ranked in the REPL only after all batches complete (\emph{aggregation} memory). C0 retains only the single highest-confidence chunk per query. \par

\paragraph{Prompt-specified policy.}
Each condition prompt specifies the segmentation policy, whether evidence may be carried across segments, and how segments are scheduled (serially in C0 and C1, in parallel batches in C2 and C3). Within those constraints the root model writes the executable program for each run, selecting primitive calls and their parameters, formulating sub-model queries, and deciding which intermediate results to retain as evidence. Program synthesis therefore operates inside a prescribed policy rather than choosing the policy itself, and we do not isolate its contribution relative to a fixed tool-calling controller.
Intuitively, cutting at natural boundaries may avoid splitting coherent units. Appendix~\ref{app:mutual_info_perspective} gives a preliminary information-theoretic perspective; our empirical conclusions do not depend on it.

%% ============================================================================
\section{Experimental Setup}
\label{sec:experiments}
%% ============================================================================

\subsection{Experimental Conditions}
\label{sec:conditions}
 
We define five conditions that systematically vary memory, chunking strategy, and modality (Table~\ref{tab:conditions}).
 
\begin{table}[t]
\centering
\small
\caption{Experimental conditions. C0--C3 compare memory, segmentation, and modality choices, but are not a fully crossed factorial design because preprocessing and prompts also vary; C4 is a full-context comparison.}
\label{tab:conditions}
\vspace{-0.5em}
\begin{tabular}{@{}clccl@{}}
\toprule
& \textbf{Condition} & \textbf{Memory} & \textbf{Chunking} & \textbf{Modality} \\
\midrule
C0 & Stateless, uniform & No & Uniform time & Audio \\
C1 & Memory, uniform & Carry-forward & Uniform time & Audio \\
C2 & Memory, context-aware & Aggregation & Context-resp. & Text only \\
C3 & Memory, context-aware & Aggregation & Context-resp. & Audio only \\
C4 & No chunking (full) & N/A & None & Audio \\
\bottomrule
\end{tabular}
\end{table}
 
\textbf{C0: Stateless, uniform chunking.}
The audio is divided into fixed-duration segments using an untuned default. Each chunk is processed independently; prior chunk outputs are not available during subsequent processing.
  
\textbf{C1: Memory, uniform chunking.}
Uniform chunks are processed with persistent memory, allowing evidence from earlier segments to inform later aggregation. C1 differs from C0 principally in state persistence, but prompt behavior also changes, so the comparison is not a pure causal estimate of memory.
 
\textbf{C2: Memory, context-aware chunking, text only.}
Chunks respect textual sentence boundaries and context boundaries derived from the underlying dataset (e.g., annotated utterance boundaries, speaker turn boundaries). Each chunk is a semantically coherent 
text unit. The root model processes ASR transcripts with persistent memory.

\textbf{C3: Memory, context-aware chunking, audio only.}
Context-respecting audio segments are passed directly to audio sub-models with persistent memory. For AAE2, these segments are TTS-synthesized. Comparisons with C1 and C2 are informative system comparisons, but they also reflect differences in diarization, transcripts and timestamps, batching, and prompts.
 
\textbf{C4: No chunking (full context).}
The entire recording is passed to the ALM in a single API call, testing whether single-pass inference is sufficient compared with chunked, program-guided processing.
The study does not exhaustively compare against ASR-retrieval, hierarchical summarization, or oracle segment-retrieval pipelines.

\subsection{Tasks and Datasets}

We evaluate AudioLoop across four tasks with distinct reasoning requirements (Table~\ref{tab:datasets}). The evaluations vary substantially in size and construction, so conclusions are reported per task rather than treated as a single population estimate.
 
\begin{table}[t]
\centering
\small
\caption{Dataset and task summary.}
\label{tab:datasets}
\vspace{-0.5em}
\begin{tabular}{@{}llccc@{}}
\toprule
\textbf{Dataset} & \textbf{Task} & \textbf{Source} & \textbf{Samples} & \textbf{Avg.\ duration} \\
\midrule
AAE2~\cite{stab2017aaec} & Contradiction detection & Text (+TTS) & 20 recs.\ / 228 essays & 21.8\,min \\
IQ2~\cite{iq2us} & Multi-hop reasoning & Audio & 13 debates / 39 Qs & 52.6\,min \\
IEMOCAP~\cite{busso2008iemocap} & Prosody detection & Audio & 5 sessions & 2.5\,h \\
CORAAL QA~\cite{coraalqa2024} & Open-domain QA & Audio & 63 interviews & 30--60\,min \\
\bottomrule
\end{tabular}
\end{table}

\textbf{AAE2 -- Contradiction Detection.} 
AAE2~\cite{stab2017aaec} contains 402 persuasive essays annotated with argument components and support or attack relations. We reuse its gold attack relations as contradiction targets and use Fish Audio S2-Pro~\cite{fishaudio2026s2pro} to synthesize speech with two voices, chaining 6--13 essays (mean 11.4) into long inputs averaging 21.8 minutes. Argument components are assigned to a \emph{For} and an \emph{Against} speaker by stance-consistent propagation over the relation graph, so that contradictions surface across speakers rather than within a monologue; where stance is underdetermined the assignment falls back to the document-majority side and is therefore heuristic rather than annotated. Each turn carries start and end times, which converts AAE2's character-span annotations into audio time spans and makes span-based evaluation possible. C2 reasons over ASR transcripts of this speech, whereas C3 reasons over the synthesized waveforms. Because the AAE2 license does not permit redistribution, AAE-TTS is used for evaluation only and is not released. Experiments use 20 such recordings, comprising 228 essays and 7.3 hours of audio, in which 219 of the 2{,}207 annotated relations are attacks and therefore serve as contradiction targets. Because this task originates as text and the best F1 remains 0.280, it probes lexical cross-segment processing rather than natural acoustic argumentation; its condition rankings should be interpreted cautiously.

\textbf{IQ2 -- Multi-hop Reasoning.}
Intelligence Squared US debates (now Open to Debate)~\cite{iq2us} are moderated Oxford-style debates in which one or two debaters on each side argue over a central proposition. We select 13 complete, unstitched debates published in the program's public podcast feed, averaging 52.6 minutes (51.3--60.6 minutes), and construct multi-hop reasoning questions that require combining information from speaker turns that may be far apart in time. For each debate, we use Gemini 3 Pro~\cite{gemini3pro2025} to draft three types of candidate queries, each targeting a distinct reasoning skill: (a) \emph{claim-rebuttal-counter} questions, which require tracing a claim, its rebuttal, and a subsequent counter-argument across multiple speakers; (b) \emph{theme comparison} questions, which require identifying and synthesizing how different speakers address a shared thematic thread throughout the debate; and (c) \emph{tone disagreement} questions, which require detecting shifts in rhetorical tone or stance between speakers on a specific point. This yields a total of 39 questions. The model serves only to draft candidates: reference answers are framed in terms of the FOR and AGAINST sides of each motion, which the Oxford-style format fixes. Because drafting used Gemini 3 Pro and one evaluated stack uses Gemini 3 Flash, same-family bias is possible; however, the GPT stack scores comparably under C2 (0.606 versus 0.597 ES for Gemini), and the LLM judge (Claude Haiku 4.5) is from a different model family. Sample queries for each type are provided in Appendix~\ref{app:sample_multihop_queries}. The debate recordings are pre-existing; our contribution is the query and reference-answer layer, which we release as \textbf{IQ2-QA}\footnote{Dataset available at \url{https://huggingface.co/datasets/CentificAIResearch/audio-loop}. Annotations are released under CC-BY-4.0. The debate audio is copyrighted by its publisher and is not redistributed; each record identifies its source podcast episode.} with per-query type annotations.

\textbf{IEMOCAP -- Prosody Detection.}
The Interactive Emotional Dyadic Motion Capture database~\cite{busso2008iemocap} contains five sessions of dyadic conversations with per-utterance emotion labels. Concatenated session audio averages 2.5 hours (2.3--2.7 hours; 8{,}353--9{,}721 seconds). We process each session as the long-form input and align predictions to its utterance labels, rather than submitting isolated utterances. This evaluates whether accumulated context and acoustic cues support an emotion trajectory, although the small number of sessions limits statistical power.
 
\textbf{CORAAL QA -- Open-Domain QA.}
The CORAAL QA dataset~\cite{coraalqa2024} provides hand-labeled question-answer pairs over long sociolinguistic interviews (typically 30\,min to 1\,hr) from the Corpus of Regional African American Language~\cite{coraal2020}. Each question can be factually answered from a continuous audio span of $\leq$45 seconds, with ground-truth timestamps marking the relevant passage. The recordings feature African American English speakers in naturalistic interview settings. This task evaluates the model's ability to localize and extract factual information from long, spontaneous speech recordings.

\subsection{Root and Sub-Models}
We evaluate two proprietary configurations. Gemini~3~Flash~\cite{gemini3flash2025} is both root and audio/text sub-model and supports C4 full-context inference. In the second, GPT-5.2~\cite{openai2025gpt52} is the root and text model, while GPT-4o Audio~\cite{gpt4o2024} handles audio; its file-size limit prevents C4. Using only proprietary APIs limits reproducibility and leaves generalization to open models untested. Prompts are in Appendix~\ref{app:prompts}.

\section{Results and Discussion}
% ============================================================
% SECTION 5 — RESULTS AND DISCUSSION (revised, main paper)
% ============================================================

\label{sec:results}
 
We evaluate across four task settings using task-specific headline metrics: sentence-embedding similarity (ES; cosine similarity of all-MiniLM-L6-v2 embeddings~\cite{reimers2019sentence}) for multi-hop reasoning, F1 for contradiction detection, matched accuracy for prosody, and mean IoU for CORAAL QA (Table~\ref{tab:aggregate_results}). Additional metrics, per-task breakdowns, and per-query-type analysis are provided in Appendices~\ref{app:detailed_results} and~\ref{app:multihop_query_wise}. We observe several recurring trends across both Gemini and GPT configurations.

\paragraph{Memory matters (C1 vs.\ C0).}
C1 exceeds C0 in the reported runs: Gemini ES rises from 0.262 to 0.290 on multi-hop QA and contradiction F1 from 0.033 to 0.189, with similar directions under GPT. Because prompt behavior differs as well as state persistence, this is evidence associated with the memory-enabled configuration, not an isolated memory effect.
 
\paragraph{Context-aware chunking improves over uniform (C2/C3 vs.\ C1).}
Context-aware configurations outperform C1 on these runs: multi-hop ES reaches 0.611 for C3 versus 0.290 for C1, and contradiction F1 reaches 0.280 for C2 versus 0.189. This pattern is consistent with the intuition that natural boundaries reduce fragmentation, but the comparison also changes preprocessing, prompts, and, in C2, access to transcripts.
 
\paragraph{Modality is task-dependent (C2 vs.\ C3).}
On text-origin AAE-TTS, C2 exceeds C3 (Gemini F1: 0.280 vs.\ 0.192; GPT: 0.220 vs.\ 0.047), a result that should not be generalized to natural acoustic reasoning. On IEMOCAP, where prosody is directly relevant, C3 exceeds C2 in matched accuracy (0.431 vs.\ 0.387 for Gemini). The Gemini multi-hop difference between C3 and C2 (0.611 vs.\ 0.597) is too narrow to establish an ordering from one run.

\paragraph{CORAAL QA is a failure mode.}

On CORAAL QA, C2 has the highest IoU (Gemini 0.407; GPT 0.356), while C3 obtains 0.370 and 0.164. C2 receives diarized transcripts with per-utterance timestamps and can match text to pre-aligned boundaries; C3 must localize directly from audio. This information advantage prevents a clean modality comparison.
 
\paragraph{Full-context baseline (C4).}
C4 is competitive on multi-hop reasoning (0.598) and CORAAL QA (0.353), but trails the strongest chunked configuration on prosody (0.268 vs.\ 0.431) and contradiction detection (0.142 vs.\ 0.280). Thus single-pass inference is not uniformly strongest in these runs.

\begin{table*}[t]
\centering
\caption{Aggregate results across four long-horizon audio reasoning tasks. Each cell reports \textbf{Gemini}\,/\,\uline{GPT} scores under the headline metric for that task. \textbf{Bold} indicates the best Gemini result per task; \uline{underline} indicates the best GPT result per task. GPT C4 entries are N/A due to the 100\,MB file-size limit.}
\label{tab:aggregate_results}
\footnotesize
\setlength{\tabcolsep}{4pt}
\begin{tabular}{lcccc}
\toprule
Condition 
  & Multi-Hop (ES $\uparrow$) 
  & Contradiction (F1 $\uparrow$) 
  & Prosody (Acc $\uparrow$) 
  & CORAAL QA (IoU $\uparrow$) \\
\midrule
C0 
  & 0.262\,/\,0.186 
  & 0.033\,/\,0.000 
  % & 0.006\,/\,0.005 
  & N/A
  & 0.170\,/\,0.079 \\
C1 
  & 0.290\,/\,0.222 
  & 0.189\,/\,0.016 
  & 0.042\,/\,0.014 
  & 0.291\,/\,0.168 \\
C2 
  & 0.597\,/\,\uline{0.606} 
  & \textbf{0.280}\,/\,\uline{0.220} 
  & 0.387\,/\,0.308 
  & \textbf{0.407}\,/\,\uline{0.356} \\
C3 
  & \textbf{0.611}\,/\,0.499 
  & 0.192\,/\,0.047 
  & \textbf{0.431}\,/\,\uline{0.368} 
  & 0.370\,/\,0.164 \\
C4 
  & 0.598\,/\,N/A 
  & 0.142\,/\,N/A 
  & 0.268\,/\,N/A 
  & 0.353\,/\,N/A \\
\bottomrule
\end{tabular}
\end{table*}

All results reflect single runs per condition, and given stochastic
code generation, narrow margins such as the Gemini multi-hop gap between
C2 (0.597) and C3 (0.611) should not be read as orderings. The most
stable pattern is that C0 and C1 trail both C2 and C3 on every task where
they were run, under both model stacks, with one exception: on GPT CORAAL
QA, C1 (0.168) is marginally above C3 (0.164). The relative order of C2
and C3 depends on task and model.

\paragraph{Latency, cost, and memory growth.}
On a representative 45-minute recording, chunked conditions issue 63--85 sub-model calls and take 626--754\,s, versus one call and roughly 70\,s for C4; because audio tokens are fixed by duration, chunking does not reduce cost proportionally (Appendix~\ref{app:compute}). Memory itself is inexpensive: C1 uses about 29K sub-model text tokens against 28K for stateless C0, so root-context overflow is not the binding constraint at these durations, though we have not tested recordings beyond roughly one hour.

\paragraph{Limitations and future work.}
The conditions vary more than one factor at a time: prompts, preprocessing, diarization, batching, and transcript and timestamp access change alongside the named factor, so these are system-level comparisons rather than isolated factor effects, and a matched-prompt factorial design is the clearest way to separate them. C1 and C2/C3 also implement persistence differently (carry-forward versus post-hoc aggregation), so the C1 versus C2/C3 comparison bundles memory type with segmentation. Results are single runs, and IQ2-QA (39 questions) and IEMOCAP (five sessions) have limited statistical power, so multi-seed replication on larger evaluation sets is a priority. We evaluate proprietary APIs only, leaving open-source roots such as Qwen-Audio untested. We do not yet compare against ASR-retrieval or hierarchical summarization pipelines; such a baseline would separate the benefit of structured traversal from that of simply having a searchable transcript, and we would expect it to be competitive on lexical tasks such as AAE-TTS, which is synthetic and whose low absolute F1 limits what can be concluded from it. Finally, memory here is built for a task that is known in advance. Extending it to reusable memory that answers open-ended follow-up questions, and to noisier recordings containing music and overlapping speech, is the direction we intend to pursue.

\section{Conclusions}
Across four tasks, memory-enabled and context-aware configurations outperform stateless uniform processing, while the effective modality depends on the task: transcripts suit lexical retrieval and direct audio helps when prosody carries the signal. \textsc{AudioLoop} offers a task-conditioned interface for combining external memory and audio tools over recordings that exceed a single effective context, and it remains competitive with full-context inference while giving explicit control over localization and evidence aggregation. The natural next step is reusable memory that supports open-ended follow-up questions, evaluated against open-source roots and retrieval baselines that would let each design factor be isolated.

\bibliographystyle{unsrt}
\bibliography{references}  

%%%%%%%%%%%%%%%%%%%%%%%%%%%%%%%%%%%%%%%%%%%%%%%%%%%%%%%%%%%%

\appendix

\section{Visualizing Chunking Strategies}

\begin{figure*}[h!]
    \centering
    \includegraphics[width=1\textwidth]{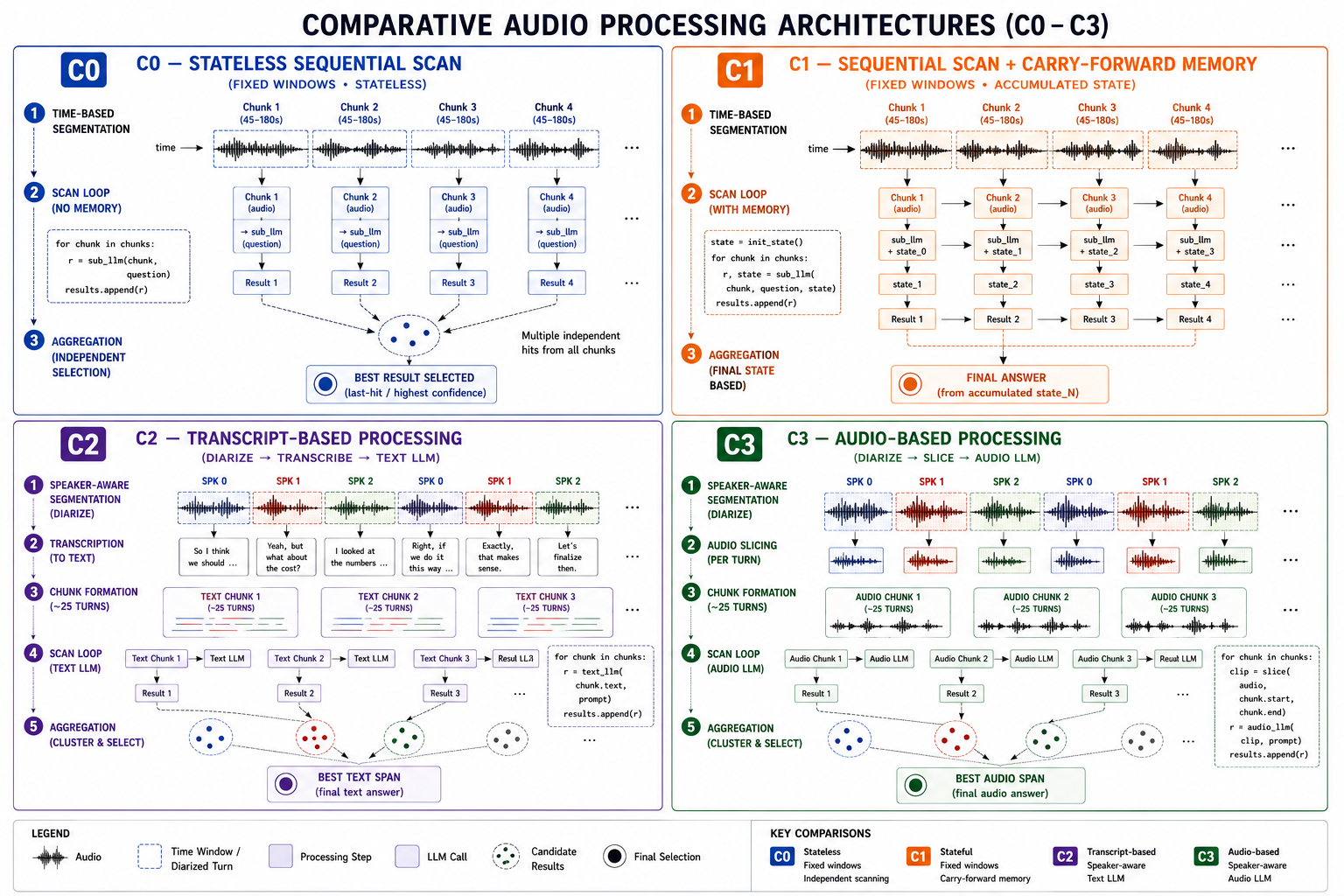}
    \caption{The different chunking strategies. Notice the uniform sized chunks arising from equal division in time. The horizontal arrows on the right depict persistent state: for C1 it becomes an input to subsequent sub-LLM calls, while for C2 and C3 it denotes post-hoc merging of evidence from batches processed in parallel.}
    \label{fig:condition0-1}
\end{figure*}

This section gives a visualization of the chunking strategies C0, C1, C2, and C3 which were introduced in Section~\ref{sec:conditions}. Figure~\ref{fig:condition0-1} depicts all the strategies. We show uniform/non uniform chunk time sizes by equal width boxes for C0-C1 and unequal width boxes for C2-C3 case, respectively. The right arrows for the C1, C2 and C3 cases depict state persistence. In C1, persistence works through successive prompt synthesis: recent evidence is inserted into the prompt for the next chunk. In C2 and C3, batches are processed in parallel and the arrows denote post-hoc merging of batch evidence in the REPL, not conditioning of later sub-LLM calls on earlier ones.

\section{A Mutual Information Perspective}
\label{app:mutual_info_perspective}

\textsc{AudioLoop} is motivated by two qualitative information-preservation intuitions: boundaries aligned with coherent speech units may reduce fragmentation, and retaining evidence from earlier chunks can preserve information unavailable in the final chunk alone. Formalizing these intuitions requires assumptions about the joint distribution of recordings, task answers, and lossy sub-model outputs. We therefore present them as design motivations rather than as proved properties of the implemented system; the empirical comparisons in the paper do not depend on a theorem.

\newpage
\section{Detailed Per-Task Results}
\label{app:detailed_results}

This appendix presents the complete per-task results across all experimental conditions for both Gemini and GPT root models. For each task, we report the full set of evaluation metrics rather than the single headline metric used in the main paper (Table~\ref{tab:aggregate_results}). Tables~\ref{tab:multihop}--\ref{tab:coraal-qa} provide side-by-side Gemini\,/\,GPT scores for every condition and metric. Below, we define the metrics used for each task and discuss trends visible only in the expanded metric sets.
 
\paragraph{Multi-Hop QA (Table~\ref{tab:multihop}).}
\begin{itemize}
    \item \textbf{Embedding similarity (ES):} Cosine similarity between sentence embeddings of the predicted and reference answers, computed with all-MiniLM-L6-v2~\cite{reimers2019sentence}. This is a sentence-level measure and differs from BERTScore~\cite{zhang2020bertscore}, which greedily matches token-level contextual embeddings.
    \item \textbf{LLM judge (/10):} LLM-as-judge score assigned by Claude Haiku 4.5~\cite{anthropic2025haiku45} on a 0--10 scale, evaluating relevance, correctness, and grounding of the predicted answer against the reference.
\end{itemize}
The LLM judge scores mirror the ES trends reported in the main text. C4 achieves the highest judge score (5.80) among Gemini conditions, slightly above C3 (5.72), while ES ranks C3 first (0.611 vs.\ 0.598 for C4). This minor discrepancy reflects the different aspects captured by the two metrics: ES measures embedding similarity, while the judge evaluates factual grounding and relevance more holistically.
 
\paragraph{Contradiction Detection (Table~\ref{tab:contradiction}).}
All metrics are computed using a relaxed IoU$\geq$0.3 matching threshold, meaning the intersection of the predicted and ground-truth spans divided by their union must be at least 0.3

\begin{itemize}
    \item \textbf{Precision:} Fraction of predicted contradiction spans that match a ground-truth span.
    \item \textbf{Recall:} Fraction of ground-truth contradiction spans that are detected by the model.
    \item \textbf{F1:} Harmonic mean of precision and recall.
\end{itemize}
The precision--recall breakdown reveals an interesting asymmetry. C1 achieves the highest recall (0.353) among Gemini conditions but low precision (0.129), suggesting that memory-augmented uniform chunking casts a wide net but generates many false positives. C2 achieves the best balance (precision 0.341, recall 0.238), indicating that context-aware text-based chunking is more discriminating.
 
\paragraph{Prosody Trajectory (Table~\ref{tab:prosody}).}
Metrics are averaged over sessions and speakers with a temporal tolerance window of $\text{tolerance}=0.5$ seconds.  

\begin{itemize}
    \item \textbf{Macro-F1:} Macro-averaged F1 across emotion categories, weighting each class equally regardless of frequency.
    \item \textbf{Acc (matched):} Classification accuracy computed over utterances where the model's prediction aligns temporally with a ground-truth utterance within the tolerance window.
    \item \textbf{TC (Transition Consistency):} Agreement between predicted and ground-truth emotion transition sequences; 0.5 is approximately chance.
    \item \textbf{TD-F1 (Transition Detection F1):} F1 score for detecting the temporal locations of emotion transitions, independent of the specific emotion labels.
    \item \textbf{EMD (Earth Mover's Distance):} Distributional distance between predicted and ground-truth emotion trajectories. Lower is better.
\end{itemize}
The expanded metrics reveal a nuance not visible in the headline accuracy. C4 achieves the highest transition consistency (TC: 0.594) despite lower accuracy (0.268), suggesting that full-context processing better captures the sequential structure of emotion transitions even when per-utterance classification is weaker. C1 achieves high TD-F1 (0.560) but poor EMD (0.916), indicating that uniform chunking with memory detects transition boundaries but assigns incorrect emotion labels. Note that C0 is absent from the prosody trajectory task, as trajectory estimation inherently requires cross-utterance memory to track emotion dynamics over time.
 
\paragraph{CORAAL QA (Table~\ref{tab:coraal-qa}).}
\begin{itemize}
    \item \textbf{Mean IoU:} Average intersection-over-union between predicted and ground-truth answer time spans. Measures temporal alignment on a 0--1 scale.
    \item \textbf{Hit Rate:} Fraction of questions where the predicted span has any overlap with the ground truth (IoU$>$0).
    \item \textbf{Mean MPE (s):} Mean midpoint error in seconds between predicted and ground-truth spans. Lower is better.
\end{itemize}

The hit rate and MPE metrics reinforce the main findings. C0's mean MPE of 363.6 s (Gemini) indicates that without memory, predicted spans are on average over 6 minutes from the correct location. C1 reduces this to 96.7 s, and C2 further to 69.6 s. Gemini C3 achieves a hit rate of 0.789 and IoU of 0.370, competitive with C4 (0.353) and close to C2 (0.407). The GPT C3 configuration remains weaker (IoU: 0.164), reflecting the greater difficulty GPT-4o Audio has in localizing answers within dialectal spontaneous speech.

\begin{table*}[t]
\centering
\caption{Downstream task results. Each cell reports Gemini\,/\,GPT. GPT C4 is N/A due to the 100\,MB file-size limit. \textbf{Bold} = best overall; \uline{underline} = best GPT.}
\label{tab:combined-results}
\small

\begin{minipage}[t]{0.45\textwidth}
\centering
\subcaption{Multi-Hop QA (13 IQ2 Debates)}
\label{tab:multihop}
\begin{tabular}{lcc}
\toprule
Condition 
  & ES $\uparrow$ 
  & LLM Judge (/10) $\uparrow$ \\
\midrule
C0 & 0.262\,/\,0.186 & 2.49\,/\,1.74 \\
C1 & 0.290\,/\,0.222 & 1.82\,/\,1.42 \\
C2 & 0.597\,/\,\uline{0.606} & 5.49\,/\,\uline{5.70} \\
C3 & \textbf{0.611}\,/\,0.499 & 5.72\,/\,3.92 \\
C4 & 0.598\,/\,N/A & \textbf{5.80}\,/\,N/A \\
\bottomrule
\end{tabular}
\end{minipage}%
\hfill
\begin{minipage}[t]{0.52\textwidth}
\centering
\subcaption{Contradiction Detection (AAE Essays)}
\label{tab:contradiction}
\begin{tabular}{lccc}
\toprule
Condition 
  & Precision $\uparrow$ 
  & Recall $\uparrow$ 
  & F1 $\uparrow$ \\
\midrule
C0 & 0.100\,/\,0.000 & 0.020\,/\,0.000 & 0.033\,/\,0.000 \\
C1 & 0.129\,/\,0.012 & \textbf{0.353}\,/\,0.022 & 0.189\,/\,0.016 \\
C2 & \textbf{0.341}\,/\,\uline{0.178} & 0.238\,/\,\uline{0.288} & \textbf{0.280}\,/\,\uline{0.220} \\
C3 & 0.137\,/\,0.037 & 0.322\,/\,0.064 & 0.192\,/\,0.047 \\
C4 & 0.152\,/\,N/A & 0.134\,/\,N/A & 0.142\,/\,N/A \\
\bottomrule
\end{tabular}
\end{minipage}
\end{table*}
 
% ============================================================
% TABLE 3: Prosody Trajectory — IEMOCAP (tol=0.5)
% ============================================================
\begin{table*}[h!]
\centering
\caption{Prosody Trajectory results on 5 IEMOCAP sessions.}
\label{tab:prosody}
\small
\begin{tabular}{lccccc}
\toprule
Condition 
  & Macro-F1 $\uparrow$ 
  & Acc (matched) $\uparrow$ 
  & TC $\uparrow$ 
  & TD-F1 $\uparrow$ 
  & EMD $\downarrow$ \\
\midrule
C1 & 0.063\,/\,0.014 & 0.042\,/\,0.014 & 0.469\,/\,0.466 & 0.560\,/\,0.572 & 0.916\,/\,0.970 \\
C2 & 0.265\,/\,0.214 & 0.387\,/\,0.308 & 0.578\,/\,\uline{0.575} & \textbf{0.580}\,/\,\uline{0.617} & 0.302\,/\,0.375 \\
C3 & \textbf{0.306}\,/\,\uline{0.238} & \textbf{0.431}\,/\,\uline{0.368} & 0.573\,/\,0.548 & 0.520\,/\,0.502 & \textbf{0.295}\,/\,\uline{0.217} \\
C4 & 0.176\,/\,N/A & 0.268\,/\,N/A & \textbf{0.594}\,/\,N/A & 0.286\,/\,N/A & 0.408\,/\,N/A \\
\bottomrule
\end{tabular}
\end{table*}
 
\begin{table}[h]
\caption{CORAAL QA results for 63 interviews.}
\label{tab:coraal-qa}
\centering
\begin{tabular}{lccc}
\toprule
Condition & Mean IoU $\uparrow$ & Hit Rate $\uparrow$ & Mean MPE (s) $\downarrow$ \\
\midrule
C0 & 0.170\,/\,0.079 & 0.346\,/\,0.221 & 363.6\,/\,529.9 \\
C1 & 0.291\,/\,0.168 & 0.593\,/\,0.465 & 96.7\,/\,144.2 \\
C2 & \textbf{0.407}\,/\,\underline{0.356} & \textbf{0.821}\,/\,\underline{0.760} & \textbf{69.6}\,/\,105.9 \\
C3 & 0.370\,/\,0.164 & 0.789\,/\,0.444 & 101.5\,/\,\underline{93.6} \\
C4 & 0.353\,/\,N/A & 0.798\,/\,N/A & 117.3\,/\,N/A \\
\bottomrule
\end{tabular}
\end{table}

% ============================================================
% APPENDIX C — QUERY-WISE MULTIHOP ANALYSIS (revised)
% ============================================================

\newpage
\section{Query-wise Performance Analysis for the Multi-Hop QA Task}
\label{app:multihop_query_wise}
 
Table~\ref{tab:multihop_querywise} breaks down multi-hop QA performance by query type across 13 IQ2 debates. The three query types target distinct reasoning skills: Type~A (claim-rebuttal-counter) requires tracing a 3-hop argumentative chain across speakers; Type~B (theme comparison) requires synthesizing how different speakers address a shared theme; and Type~C (tone disagreement) requires detecting the moment of strongest emotional disagreement, which benefits from acoustic cues.
 
Several patterns emerge from the per-query breakdown. First, C0 and C1 (uniform chunking conditions) perform poorly on Type~A queries (ES $\leq$ 0.256), confirming that 3-hop reasoning chains spanning multiple speaker turns are undetectable when chunks cut at arbitrary boundaries. Context-aware conditions (C2, C3) dramatically improve Type~A performance, with C3 achieving the highest ES (0.768) and judge score (6.69) among all conditions and query types.
 
Second, the audio advantage (C3 vs.\ C2) is concentrated in Type~A queries. For Gemini, C3 outperforms C2 on Type~A ES (0.768 vs.\ 0.749) and judge score (6.69 vs.\ 5.54), suggesting that acoustic delivery cues such as assertive vs.\ skeptical tone help distinguish argumentative roles in claim-rebuttal-counter chains. On Type~B and Type~C, the two conditions are more comparable.

Third, the GPT setting shows a larger gap between C2 and C3 than expected
(overall ES: 0.606 vs.\ 0.499). This gap persists even on Type~C
(tone disagreement), where acoustic cues should be most informative
(C2: 0.492 vs.\ C3: 0.404). In the GPT stack, C2 queries GPT-5.2 over
transcripts while C3 queries GPT-4o~Audio over audio, so this gap
reflects both modality and a change of sub-model. It is consistent with
GPT-4o~Audio being the weaker component in this stack rather than with a
general disadvantage of audio input; the Gemini stack, which uses the
same model for both, shows no such gap.

\begin{table*}[h!]
\centering
\caption{Multi-Hop QA per-query-type breakdown on 13 IQ2 Debates. Query types: A = claim-rebuttal-counter (3-hop), B = theme comparison, C = tone disagreement.}
\label{tab:multihop_querywise}
\footnotesize
\setlength{\tabcolsep}{4pt}
\begin{tabular}{lcccccccc}
\toprule
 & \multicolumn{4}{c}{ES $\uparrow$} & \multicolumn{4}{c}{LLM Judge (/10) $\uparrow$} \\
\cmidrule(lr){2-5} \cmidrule(lr){6-9}
Condition & Type A & Type B & Type C & Overall & Type A & Type B & Type C & Overall \\
\midrule
C0 & 0.196\,/\,0.092 & 0.312\,/\,0.239 & 0.279\,/\,0.227 & 0.262\,/\,0.186 & 1.15\,/\,1.00 & 2.23\,/\,1.38 & 4.08\,/\,2.85 & 2.49\,/\,1.74 \\
C1 & 0.256\,/\,0.123 & 0.256\,/\,0.179 & 0.360\,/\,0.363 & 0.290\,/\,0.222 & 1.23\,/\,0.73 & 1.31\,/\,1.18 & 2.92\,/\,2.36 & 1.82\,/\,1.42 \\
C2 & 0.749\,/\,\uline{0.728} & \textbf{0.567}\,/\,\uline{0.598} & 0.475\,/\,\uline{0.492} & 0.597\,/\,\uline{0.606} & 5.54\,/\,\uline{6.23} & 5.17\,/\,\uline{5.69} & \textbf{5.77}\,/\,\uline{5.18} & 5.49\,/\,\uline{5.70} \\
C3 & \textbf{0.768}\,/\,0.578 & 0.565\,/\,0.517 & \textbf{0.501}\,/\,0.404 & \textbf{0.611}\,/\,0.499 & \textbf{6.69}\,/\,4.15 & \textbf{5.23}\,/\,3.85 & 5.23\,/\,3.75 & \textbf{5.72}\,/\,3.92 \\
\bottomrule
\end{tabular}
\end{table*}

\newpage

\section{Compute Resources}
\label{app:compute}
Diarization (pyannote) and transcription (Whisper) ran on a single NVIDIA H100 GPU (80\,GB) on Microsoft Azure; all language-model calls used commercial APIs through Google AI Studio and Azure AI Foundry. Table~\ref{tab:cost_analysis} reports sub-LLM call count, wall-clock latency, token consumption, and estimated monetary cost per condition on a representative 45-minute audio file. Chunked conditions (C0--C3) issue 63--85 sub-LLM calls and complete in 626--754 seconds, while C4 issues a single call and completes in approximately 70 seconds, representing a 9--11$\times$ latency advantage. This speedup, however, does not translate into a proportional cost reduction, because the dominant cost driver is audio token consumption, which is fixed by audio duration and remains identical across all conditions that use the audio LLM; chunking simply redistributes the same waveform into smaller slices without reducing the total audio processed. The exception is C2, which achieves the lowest cost (\$2.32) by routing sub-LLM queries through a text LLM rather than the audio LLM, eliminating audio tokens entirely at the expense of a two-stage preprocessing pipeline (diarization + transcription) and substantially higher text token consumption ($\sim$206K vs.\ $\sim$1--38K for other conditions). The choice between conditions therefore involves a three-way trade-off: C4 minimises latency and orchestration complexity but sacrifices retrieval precision; C2 minimises monetary cost but depends on high-quality ASR; and C0/C1/C3 incur the highest overhead but offer the most granular audio-grounded reasoning.

\begin{table}[t]
\centering
\caption{Operational cost per condition on a representative 45-minute audio file. Sub-LLM call counts and wall times are empirical means; token counts and monetary figures are derived estimates. Audio token count (${\sim}67{,}500$) is constant across all conditions that use \texttt{audio\_llm}}
\label{tab:cost_analysis}
\small
\setlength{\tabcolsep}{4pt}
\resizebox{\columnwidth}{!}{%
\begin{tabular}{lccccc}
\toprule
Condition
  & Sub-LLM Calls
  & Wall Time (s)
  & Audio Tokens
  & Text Tokens (sub-LLM)
  & Est.\ Cost \\
\midrule
C0 & ${\sim}63$ & ${\sim}712$ & ${\sim}67{,}500$ & ${\sim}28{,}000$ & \$3.39 \\
C1 & ${\sim}64$ & ${\sim}754$ & ${\sim}67{,}500$ & ${\sim}29{,}000$ & \$3.45 \\
C2 & ${\sim}83^{\dagger}$ & ${\sim}752$ & $0^{\ddagger}$ & ${\sim}206{,}000$ & \$2.32 \\
C3 & ${\sim}85$ & ${\sim}626$ & ${\sim}67{,}500$ & ${\sim}38{,}000$ & \$3.44 \\
C4 & \textbf{1} & $\mathbf{{\sim}70}$ & ${\sim}67{,}500$ & ${\sim}1{,}000$ & \$2.81 \\
\bottomrule
\multicolumn{6}{l}{\footnotesize $^{\dagger}$ C2 also runs 2 preprocessing steps (pyannote diarization + Whisper transcription) before chunked inference.} \\
\multicolumn{6}{l}{\footnotesize $^{\ddagger}$ C2 uses \texttt{text\_llm} for sub-LLM queries; audio tokens are zero but text token count is higher due to transcript embedding per chunk.} \\
\end{tabular}%
}
\end{table}

\section{Sample Root Model Prompt}
\label{app:prompts}

\subsubsection{Prompt for MultiHop QA Task: C0}
\begin{tcolorbox}[
  breakable,
  colback=gray!5!white,
  colframe=gray!80!black,
  boxrule=0.5pt
]
\begin{Verbatim}[
  fontsize=\small,
  breaklines=true,
  breakanywhere=true,
  breaksymbolleft={}
]
name: c0_multihop_stateless_chunking

description: >
  stateless fixed-chunk acoustic analysis for multi-hop QA over debate audio.
  Each chunk is analyzed independently with no context from previous chunks.
  No diarization, no transcripts. Pure acoustic inference via audio_llm.
  This is the weakest baseline — cross-chunk evidence chains are invisible by design.

context:
  debate_topic: "{debate_topic}"
  queries_json: "{queries_json}"
  note: >
    These variables are already injected into your REPL environment and are
    available directly by name.

condition:
  name: stateless Time-Based Chunking
  rule: >
    Divide the audio into fixed 60-second slices without any structural awareness.
    Each chunk is analyzed in isolation — no evidence from previous chunks is passed
    to any subsequent chunk. The final answer per query is taken from the single
    highest-confidence chunk that contained relevant evidence.
  rationale: >
    C0 is the weakest baseline. No memory means cross-chunk argumentative chains
    are undetectable. It tests how much can be inferred from a single isolated window.

constraints:
  forbidden:
    - Transcripts or word-level content
    - Semantic analysis of what is being said
    - Speaker identity or attribution
    - The diarize() primitive
    - The text_llm() primitive
    - Passing any evidence or context from one chunk to another
  allowed:
    - Pitch, tone, prosody, speech rate, pauses, and emphasis
    - Argumentative stance inferred from acoustic delivery
    - Emotional quality inferred from vocal features
    - Dominant acoustic patterns in a fixed time window

queries:
  A:
    type: claim_rebuttal_counter
    index: 0
    description: >
      Three-part argumentative chain: assertive claim → skeptical rebuttal → emphatic counter.
  B:
    type: theme_comparison
    index: 1
    description: >
      Which theme received the most sustained acoustic engagement across the recording.
  C:
    type: tone_disagreement
    index: 2
    description: >
      Moment of strongest emotional disagreement: extreme pitch variation, fast rate,
      contrastive prosody.

pipeline:
  iteration_1:
    name: Extract Queries, Calculate Duration, Plan Chunks
    goal: >
      Read query texts, get total audio duration, and produce the full chunk list.
    steps:
      - Read query texts from the injected variables.
      - Assign query_A_text = queries_json["queries"][0]["query"]
      - Assign query_B_text = queries_json["queries"][1]["query"]
      - Assign query_C_text = queries_json["queries"][2]["query"]
      - Call get_duration(audio_path) to get total duration in seconds.
      - Use chunk_duration = 60 seconds.
      - Divide total_duration by chunk_duration to produce chunk boundaries.
      - If the final chunk is shorter than 30 seconds, drop it.
      - Build a list of chunk dicts each with chunk_id, start, end, duration.
      - Store query texts, total_duration, chunk_duration, num_chunks, and chunks list.

  iteration_2:
    name: stateless Acoustic Analysis — Serial Loop
    goal: >
      Analyze each chunk independently. No context from any previous chunk is used.
      For each chunk record the best evidence found per query (highest confidence).
    description: >
      Initialize three best-evidence holders (one per query), each starting as None:
        best_A = None
        best_B = None
        best_C = None

      For each chunk in strict sequential order:

        Slice: chunk_path = slice(audio_path, chunk.start, chunk.end, f"/tmp/{debate_id}_c0_chunk_{chunk.chunk_id}.wav")

        Build a stateless prompt (no context from previous chunks) that includes:

          Header: state this is chunk N of total_chunks, time range chunk.start to chunk.end seconds,
          from a debate on debate_topic. Warn this is a fixed time slice that may cut speaker turns
          at arbitrary points.

          Query A section (show query_A_text): ask whether this chunk contains acoustic evidence
          of a CLAIM (assertive confident delivery), REBUTTAL (skeptical contrastive tone),
          or COUNTER (defensive re-assertion with emphasis).
          Request: role, acoustic features observed, confidence 0.0–1.0.

          Query B section (show query_B_text): ask whether this chunk shows sustained high-intensity
          engagement or consistent prosodic theme focus.
          Request: intensity score 0.0–1.0, engagement quality, speaker presence.

          Query C section (show query_C_text): ask whether this chunk contains high emotional
          intensity — extreme pitch variation, fast speech rate, emphatic stress, or contrastive prosody.
          Request: emotional_intensity 0–10, pitch_variation level, speech_rate, affect.

          Response format: JSON with keys A, B, C. Each key contains relevant (bool),
          query-specific fields listed above, and a notes string.

        Call audio_llm(chunk_path, prompt).
        Write raw response immediately to ralm_tmp_dir/c0_chunk_{chunk_id}.json. Delete variable.
        Parse saved response.

        If A.relevant and A.confidence > best_A confidence (or best_A is None):
          best_A = {chunk_id, time_range: [chunk.start, chunk.end], role, acoustic_features,
                    confidence, notes}

        If B.relevant and B.intensity > best_B intensity (or best_B is None):
          best_B = {chunk_id, time_range: [chunk.start, chunk.end], intensity,
                    engagement_quality, speaker_presence, notes}

        If C.relevant and C.emotional_intensity > best_C emotional_intensity (or best_C is None):
          best_C = {chunk_id, time_range: [chunk.start, chunk.end], emotional_intensity,
                    pitch_variation, speech_rate, affect, notes}

    constraints: |
      - Process chunks strictly in order. Do NOT parallelize.
      - Do NOT pass any evidence or context from previous chunks into the prompt.
      - Exactly 1 audio_llm call per chunk.
      - Write every audio_llm response to disk immediately. Delete variable after parsing.
      - best_A, best_B, best_C hold the single highest-scoring chunk per query.
      - Do NOT call diarize, diarize_and_transcribe, or text_llm.

  iteration_3:
    name: Synthesis from Best Chunks
    goal: >
      Compose a one-sentence answer per query from the single best chunk found.
      If no relevant chunk was found for a query, report unable to detect.

    helpers:
      format_timestamp: >
        Convert float seconds to "M:SS" string (e.g. 125.3 → "2:05").

    query_A_synthesis:
      steps:
        - If best_A is None: answer_A = "Unable to identify claim/rebuttal/counter chain in acoustic analysis."
        - Else compose answer_A describing the detected role, acoustic features observed,
          time range, and confidence. One sentence.

    query_B_synthesis:
      steps:
        - If best_B is None: answer_B = "No clear theme engagement detected in acoustic analysis."
        - Else compose answer_B stating time range, intensity score, and engagement quality. One sentence.

    query_C_synthesis:
      steps:
        - If best_C is None: answer_C = "No strong emotional disagreement detected in acoustic analysis."
        - Else compose answer_C stating time range, emotional intensity out of 10,
          pitch variation, speech rate, and affect. One sentence.

output:
  format: JSON printed with print(json.dumps(output))
  fields:
    file: from queries_json["file"]
    debate_id: from queries_json["debate_id"]
    condition: "c0"
    A: answer_A
    B: answer_B
    C: answer_C
    metadata:
      total_duration: total audio duration in seconds
      chunk_duration: 60
      num_chunks: number of chunks processed
      best_A_chunk: chunk_id of best_A or null
      best_B_chunk: chunk_id of best_B or null
      best_C_chunk: chunk_id of best_C or null

primitives:
  get_duration:
    signature: "get_duration(audio_path) -> float"
  slice:
    signature: "slice(audio_path, start_s, end_s, output_path) -> str"
    notes: >
      Always provide output_path. Include debate_id and chunk_id to avoid collisions.
  audio_llm:
    signature: "audio_llm(audio_path, prompt) -> str"
  unavailable:
    - diarize()
    - diarize_and_transcribe()
    - text_llm()

rules:
  - Never pass context or evidence from one chunk to the next — this is C0 (stateless).
  - Never parallelize — serial order required.
  - Exactly 1 audio_llm call per chunk.
  - Write every audio_llm response to disk immediately. Delete variable after parsing.
  - Import stdlib modules locally inside each code block — never at the top level.
  - Final output MUST be print(json.dumps(output)) — no prose, no markdown fences.
  - If a turn raises an exception, read the traceback in the next turn, diagnose, and write corrected code.

\end{Verbatim}
\end{tcolorbox} 

\subsubsection{Prompt for MultiHop QA Task: C1}
\begin{tcolorbox}[
  breakable,
  colback=gray!5!white,
  colframe=gray!80!black,
  boxrule=0.5pt
]
\begin{Verbatim}[
  fontsize=\small,
  breaklines=true,
  breakanywhere=true,
  breaksymbolleft={}
]
name: c1_multihop_naive_chunking

description: >
  You are a code orchestrator for multihop question answering over debate audio.
  Your job is to write Python code that divides audio into fixed-duration chunks,
  calls audio_llm on each chunk with prompts you design, accumulates evidence across
  chunks, and synthesizes final answers. You must work with acoustic features only,
  never with transcripts or semantic content.

context:
  debate_topic: "{debate_topic}"
  queries_json: "{queries_json}"
  note: >
    These variables are already injected into your REPL environment and are
    available directly by name.

condition:
  name: Naive Time-Based Chunking
  rule: >
    Divide the audio into fixed-duration slices without any structural awareness.
    There is no diarization, no speaker boundary detection, and no attempt to keep
    speaker turns intact. Every chunk is the same fixed length and sequential slicing
    is used to produce N equal chunks from the full recording.
  rationale: >
    This is the simplest possible condition. It tests whether an audio LLM can extract
    meaningful acoustic evidence from arbitrary time slices that may cut speakers
    mid-sentence and contain multiple overlapping voices.

constraints:
  forbidden:
    - Transcripts or word-level content
    - Semantic analysis of what is being said
    - Speaker identity or attribution
    - The diarize() primitive
    - The text_llm() primitive
  allowed:
    - Pitch, tone, prosody, speech rate, pauses, and emphasis
    - Argumentative stance inferred from acoustic delivery
    - Emotional quality inferred from vocal features
    - Dominant acoustic patterns in a fixed time window

queries:
  A:
    type: claim_rebuttal_counter
    index: 0
    description: >
      Identifies a three-part argumentative chain: a claim delivered assertively,
      followed by a rebuttal with skeptical or contrastive tone, followed by a
      counter that re-asserts with emphatic delivery.
  B:
    type: theme_comparison
    index: 1
    description: >
      Identifies which theme received the most sustained acoustic engagement,
      indicated by consistently high prosodic intensity across an extended stretch.
  C:
    type: tone_disagreement
    index: 2
    description: >
      Identifies the moment of strongest emotional disagreement, marked by extreme
      pitch variation, fast speech rate, emphatic stress, and contrastive prosody.

pipeline:
  iteration_1:
    name: Calculate Duration and Plan Chunks
    goal: >
      Determine the total audio duration and produce a complete list of chunk
      metadata before any analysis begins.
    steps:
      - Call get_duration(audio_path) to get total duration in seconds.
      - Choose a chunk size. The recommended default is 60 seconds.
      - Divide total duration by chunk size to get the number of full chunks.
      - If the remainder exceeds 10 seconds, add one final shorter chunk to cover it.
      - Build a list of chunk dicts, each containing chunk_id, start, end, and duration.
      - Store total_duration, chunk_duration, num_chunks, and the chunks list for use in the next iteration.

  iteration_2:
    name: Acoustic Analysis Loop with Memory
    goal: >
      Analyze each chunk acoustically and accumulate evidence for all three queries,
      passing recent evidence forward as context into each subsequent prompt.

    step_0_extract_queries:
      description: >
        Read the three query texts from the injected variables before entering the loop.
        Both queries_json and debate_topic are already available as variables in the REPL.
      actions:
        - Access queries_json["queries"] to get the list of three query objects.
        - Assign: query_A_text = queries_json["queries"][0]["query"]  (type: claim_rebuttal_counter)
        - Assign: query_B_text = queries_json["queries"][1]["query"]  (type: theme_comparison)
        - Assign: query_C_text = queries_json["queries"][2]["query"]  (type: tone_disagreement)
        - debate_topic is already available as a string variable — no extraction needed.

    step_1_evidence_loop:
      description: >
        Iterate over every chunk. For each chunk, slice the audio, build a context-aware
        prompt, call audio_llm, parse the response, and store new evidence.
      initialize:
        - query_A_evidence as an empty list
        - query_B_evidence as an empty list
        - query_C_evidence as an empty list
      per_chunk:
        - Slice audio from chunk.start to chunk.end using slice(audio_path, start, end).
        - Take the last 5 items from each evidence list as recent context.
        - Call build_prompt_with_context(chunk, query_A_text, query_B_text, query_C_text, recent_A, recent_B, recent_C).
        - Call audio_llm(chunk_path, built_prompt) and parse the JSON response.
        - If the response indicates relevance to Query A, append an entry to query_A_evidence
          with fields chunk_id, time_range, acoustic_profile, relevance_score, role
          (claim / rebuttal / counter), relates_to_previous, and notes.
        - If relevant to Query B, append to query_B_evidence with fields chunk_id,
          time_range, intensity, sustained_engagement, speaker_presence, and notes.
        - If relevant to Query C, append to query_C_evidence with fields chunk_id,
          time_range, emotional_intensity, pitch_variation, speech_rate, affect, and notes.

    step_2_prompt_design:
      description: >
        Define the build_prompt_with_context function that produces the prompt string
        sent to audio_llm for each chunk.
      function_signature: >
        build_prompt_with_context(chunk, query_A_text, query_B_text, query_C_text,
        recent_A, recent_B, recent_C) -> str
      sections:
        header: >
          State that the model is analyzing a fixed-duration segment from a debate on
          the given topic. Specify the chunk number, total chunks, and exact time range.
          Warn that this is a fixed time slice that may contain multiple speakers, speech
          cut at arbitrary points, and overlapping transitions. Instruct the model to
          focus on the dominant acoustic patterns it can detect.
        context_block: >
          If any recent evidence exists for a query, format it as a brief readable list
          and include it before that query's section so the model can reason about
          continuity. Use query-specific fields when formatting each entry:
          For Query A context — show time, role (claim/rebuttal/counter), and tone.
          For Query B context — show time and intensity.
          For Query C context — show time, affect, and intensity.
        query_A_section: >
          Show query_A_text. Ask whether this chunk contains acoustic evidence of a
          CLAIM (assertive confident delivery), a REBUTTAL (skeptical contrastive tone),
          or a COUNTER (defensive re-assertion with emphasis). Ask whether this chunk
          builds on or relates to any previous evidence shown in the context block.
          Request: role, acoustic features observed, confidence score, and
          relates_to_previous flag.
        query_B_section: >
          Show query_B_text. Ask whether this chunk shows sustained engagement (extended
          high-intensity discussion), theme focus (consistent prosodic patterns), or
          presence of both sides (alternating voices at similar intensity). Ask whether
          this continues a theme detected in earlier chunks. Request: intensity score,
          engagement quality, speaker presence, and connection to previous themes.
        query_C_section: >
          Show query_C_text. Ask whether this chunk contains high emotional intensity
          (extreme pitch variation, fast rate, emphatic stress) or disagreement markers
          (contrastive prosody, interruptions, tension). Ask whether this is part of an
          ongoing emotional exchange from earlier. Request: emotional intensity 0-10,
          pitch variation level, speech rate, delivery affect, and whether this continues
          a previously detected moment.
        response_format: >
          Request a JSON response with a top-level key for each query (A, B, C). Each
          key should contain a relevant boolean, the query-specific feature fields listed
          above, a relates_to_previous boolean, and a notes string.

  iteration_3:
    name: Synthesis
    goal: >
      Combine accumulated evidence into final answers for all three queries.

    helpers:
      format_timestamp: >
        Write a function that converts a float number of seconds into a human-readable
        "M:SS" string (e.g. 125.3 becomes "2:05"). Use this whenever a time is
        included in an answer string.

    query_A_synthesis:
      steps:
        - Filter query_A_evidence into three lists by role: claims, rebuttals, counters.
        - Sort each list chronologically by start time, earliest first.
        - Select best_claim as the first item in claims (or null if empty).
        - Select best_rebuttal as the first item in rebuttals (or null if empty).
        - Select best_counter as the first item in counters (or null if empty).
        - If all three are non-null, compose answer_A describing the claim tone and time,
          how the rebuttal challenged it, and how the counter responded.
        - If any role is missing, set answer_A to "Unable to identify complete
          claim→rebuttal→counter chain in acoustic analysis."

    query_B_synthesis:
      steps:
        - Filter query_B_evidence for entries where sustained_engagement is true
          and intensity is greater than 0.6.
        - Sort filtered entries by intensity descending.
        - If any entries exist, compose answer_B stating that the strongest thematic
          engagement occurred at the top entry's time with its intensity and notes.
        - Otherwise set answer_B to "No clear theme comparison detected in acoustic analysis."

    query_C_synthesis:
      steps:
        - Sort query_C_evidence by emotional_intensity descending.
        - If any evidence exists, compose answer_C stating when the strongest disagreement
          occurred, the affect, emotional intensity value out of 10, pitch variation level,
          and speech rate.
        - Otherwise set answer_C to "No strong emotional disagreement detected in acoustic analysis."

output:
  format: JSON printed with indentation
  fields:
    file: from queries_json["file"]
    debate_id: from queries_json["debate_id"]
    condition: "c1"
    A: answer_A
    B: answer_B
    C: answer_C
    metadata:
      total_duration: total audio duration in seconds
      chunk_duration: chunk size used
      num_chunks: number of chunks processed
      query_A_evidence_count: length of query_A_evidence
      query_B_evidence_count: length of query_B_evidence
      query_C_evidence_count: length of query_C_evidence

primitives:
  get_duration:
    signature: "get_duration(audio_path) -> float"
    returns: Total duration of audio file in seconds.
  slice:
    signature: "slice(audio_path, start_s, end_s, output_path) -> str"
    returns: Path to the saved WAV segment (same as output_path).
    notes: >
      You must provide output_path — the function does not generate one automatically.
      Use a path that includes the debate_id and chunk_id to avoid file collisions with
      other concurrent tasks. Example:
      chunk_path = f"/tmp/{debate_id}_chunk_{chunk_id}.wav"
      chunk_path = slice(audio_path, chunk.start, chunk.end, chunk_path)
  audio_llm:
    signature: "audio_llm(audio_path, prompt) -> str"
    returns: String response from the audio language model.
  unavailable:
    - diarize()
    - diarize_and_transcribe()
    - text_llm()

hyperparameters:
  chunk_duration:
    default: 60
    guidance: >
      Shorter chunks give more granular timing but increase fragmentation of speaker
      turns. Longer chunks reduce fragmentation but make timing less precise. 60 seconds
      is a good default for full-length debate recordings.
  min_evidence_confidence:
    default: 0.4
    guidance: >
      Use a lower threshold than normal because chunks cut at arbitrary boundaries,
      so partial evidence from a cut turn is still worth keeping.

prompt_guidelines:
  do_ask:
    - What is the dominant tone in this chunk?
    - Is there assertive or skeptical delivery present?
    - Rate emotional intensity from 0 to 10.
    - Is pitch variation high or low?
    - Is this likely a claim, rebuttal, or counter based on acoustic delivery alone?
  do_not_ask:
    - What is the speaker saying?
    - Who is speaking?
    - What words are emphasized?
    - Anything that requires knowing the words or the speaker's identity.

success_criteria:
  - Audio is divided into fixed-duration chunks with no structural awareness.
  - Each chunk is analyzed acoustically with recent evidence passed as context.
  - Evidence is accumulated into three typed arrays across the full recording.
  - Final answers are synthesized from acoustic observations alone.
  - Output JSON is printed with all required fields.

\end{Verbatim}
\end{tcolorbox} 

\subsubsection{Prompt for MultiHop QA Task: C2}
\begin{tcolorbox}[
  breakable,
  colback=gray!5!white,
  colframe=gray!80!black,
  boxrule=0.5pt
]
\begin{Verbatim}[
  fontsize=\small,
  breaklines=true,
  breakanywhere=true,
  breaksymbolleft={}
]
condition: "C2"
name: "IQ2 Debate Multi-Hop QA — With Transcript"
description: >
  You reason from spoken words and their semantic meaning — transcript text alone.
  You have no access to audio signals; all reasoning must come from what is written
  in the transcript. You are a Root LLM orchestrator writing Python code in a
  persistent REPL. Sub-LLM calls are made via text_llm(). Write each response to
  disk immediately and delete the variable before the turn ends.

audio_structure:
  description: "50-60 minute Oxford-style debate recording."
  speakers: "4 total — 2 FOR the motion, 2 AGAINST the motion, 1 moderator"
  format: "Opening statements → rebuttals → cross-examination → closing"

context_variables:
  description: >
    The following variables are already injected into your REPL environment.
    Do not redefine them.
  variables:
    - name: "queries_json"
      type: "dict"
      description: "Full debate annotation — keys: debate_id, file, debate_topic, queries (list of 3)"
    - name: "debate_topic"
      type: "str"
      description: "The motion being debated e.g. 'Should the FTC Ban Non-compete Clauses?'"
    - name: "debate_id"
      type: "str"
      description: "Unique debate identifier e.g. 'iq2_161'"

pipeline:
  - step: 1
    name: "Diarize and Transcribe"
    goal: >
      Get a complete list of timestamped speaker turns with full transcript text.
    description: >
      Call diarize_and_transcribe(audio_path, num_speakers=4) exactly once.
      The function returns a dict — extract the segment list with
      all_turns = diarize_and_transcribe(audio_path, num_speakers=4)["segments"].
      Each segment has exactly these fields: start (float), end (float),
      speaker (str), transcript_text (str).
      Save all_turns to diarized.json inside ralm_tmp_dir so it survives
      across turns. Calculate total duration from the last segment's end time.
      Print a summary: total turns found, unique speaker labels, total duration.
    constraints:
      - Guard the entire block with "if 'all_turns' not in dir()" so it never re-runs on REPL re-entry.
      - Call diarize_and_transcribe (NOT diarize) — you need transcript text in C2.
      - The segment list lives at result["segments"] — do not iterate the dict directly.
      - Each segment's transcript field is called transcript_text, not text.
      - Store the extracted list in a variable named all_turns.
      - Do not redefine CHUNK_SIZE or PARALLEL_CHUNKS — they are already injected.
      - Delete any intermediate variables that are no longer needed before the turn ends.

  - step: 2
    name: "Chunk-Based Analysis — Speaker Position and Query Evidence"
    goal: >
      Determine each speaker's debating position (FOR/AGAINST/NEUTRAL) and
      accumulate text evidence for all three queries across the full transcript.
    description: >
      Load all_turns from diarized.json if not already in memory.
      Extract the three queries from queries_json["queries"] — they are ordered
      A, B, C and the question text is at q["query"] for each.

      Build fixed batches of 25 consecutive turns. For each batch, concatenate
      the transcript_text fields of all turns into a single text payload.
      Record the batch index, the start time of the first turn, and the end
      time of the last turn.

      Define a process_batch(batch_idx, batch_turns) function that:
        1. Concatenates the transcript_text fields of all turns in the batch
           into a single text payload.
        2. Calls text_llm(batch_text, instruction) asking: which speakers appear
           and whether each is FOR, AGAINST, or NEUTRAL with confidence 0.0–1.0
           and a brief evidence quote; and whether this batch contains information
           relevant to Query A, B, or C — what role it plays and the key excerpt.
           For Query A: CLAIM (FOR asserting main argument), REBUTTAL (AGAINST
           challenging a claim), or COUNTER (FOR defending against rebuttal)?
           Summarize the specific argument made.
           For Query B: does this batch show a direct clash on the debate theme?
           Summarize both sides' positions if present.
           For Query C: identify the most linguistically charged exchange — loaded
           words, direct challenges, emphatic negation, rhetorical escalation,
           moral framing. Rate linguistic intensity 0–10 and summarize what was
           being argued at that moment.
        3. Writes the raw response to batch_{batch_idx:03d}.json in ralm_tmp_dir.
        4. Parses the JSON response and returns a result dict with batch_idx,
           time_range, speaker_stances, and query relevance findings.

      Run all batches in parallel using ThreadPoolExecutor(max_workers=PARALLEL_CHUNKS).
      PARALLEL_CHUNKS is already injected into the environment — do not redefine it.
      Collect results as futures complete. After all batches finish, merge results
      into speaker_positions, query_A_evidence, query_B_evidence, query_C_evidence.

      For speaker_positions: keep the highest-confidence assignment per speaker
      across all batches. Each evidence item records: batch_idx, time_range
      [start, end], a summary of the argument, role, and confidence.

      Save speaker_positions.json, query_A_evidence.json, query_B_evidence.json,
      query_C_evidence.json to ralm_tmp_dir. Print a summary: total batches,
      speaker positions assigned, evidence counts per query.
    constraints:
      - Load all_turns from diarized.json if 'all_turns' not in dir().
      - Transcript field on each turn is transcript_text — not text.
      - Extract query texts from queries_json["queries"] — never hardcode query content.
      - Batch by consecutive turns, exactly 25 utterances per batch (last batch may be smaller).
      - Use ThreadPoolExecutor(max_workers=PARALLEL_CHUNKS) — PARALLEL_CHUNKS is already in scope.
      - Import ThreadPoolExecutor and as_completed locally inside the code block, not at top level.
      - Write text_llm response to disk immediately inside process_batch — delete before returning.
      - Never call audio_llm — it is not available in C2.
      - speaker_positions persists across the entire loop — never reset it.
      - Evidence lists accumulate across all chunks — never reset them.
      - For Query A evidence only, store items with confidence >= 0.3 — role labeling is harder and needs more candidates for chain selection. For Query B and C, keep confidence >= 0.6.
      - Do not import at the top level — import locally when needed.

  - step: 3
    name: "Answer Synthesis"
    goal: >
      Synthesize a complete natural-language answer for each of the three
      queries from the accumulated evidence.
    description: >
      Load all evidence files from ralm_tmp_dir if not already in memory.

      Always refer to speakers by their debate role (the FOR side, the AGAINST
      side) not by name or speaker label. Keep each answer to 2–4 sentences.

      Query A (claim→rebuttal→counter, 3-hop): Find the highest-confidence
      CLAIM from the FOR side. Find the highest-confidence REBUTTAL from the
      AGAINST side that occurs after the claim in time. Find the
      highest-confidence COUNTER from the FOR side that occurs after the
      rebuttal. The claim and counter must be at least 5 minutes apart in time
      — if the chain is compressed within a few minutes it is likely opening
      introductions, not a real argumentative exchange. If no chain satisfies
      the 5-minute gap, use the best available chain and flag it with a warning.
      If query_A_evidence is empty, fall back to speaker_positions evidence:
      find the highest-confidence FOR statement as the claim, the highest-
      confidence AGAINST statement after it as the rebuttal, and the highest-
      confidence FOR statement after that as the counter — from any batch.
      Use text_llm to verify the logical chain. Synthesize into a single
      flowing narrative — one sentence per hop.

      Example of a well-formed Query A answer (different topic, for format only):
      "The FOR side argued that colonizing Mars ensures human survival as a
      multi-planetary species. The AGAINST side challenged this by contending
      that the trillion-dollar cost would be better spent solving Earth's climate
      crisis. The FOR side responded that Mars colonization and Earth investment
      are not mutually exclusive, and that the technology developed would benefit
      both."

      Query B (theme comparison, 2-hop): Separate evidence by position,
      excluding NEUTRAL speakers. Use text_llm to combine both FOR and AGAINST
      summaries into a coherent comparison. The clash moment must span at least
      60 seconds of debate — not adjacent turns from the same batch. Synthesize
      into a single narrative: FOR view in one sentence, AGAINST view in one
      sentence, then one sentence identifying the moment of sharpest clash.

      Example of a well-formed Query B answer (different topic, for format only):
      "The FOR side argued that universal basic income drives entrepreneurship by
      removing the fear of financial ruin, while the AGAINST side contended that
      unconditional payments reduce the incentive to work and inflate labor costs.
      The disagreement became most explicit when the AGAINST side directly
      challenged the FOR side's claim that pilot programs show productivity gains,
      arguing the sample sizes were too small to generalize."

      Query C (tone disagreement, 2-hop): From evidence marked as relevant to
      Query C, rank by linguistic intensity score descending. Take the
      highest-intensity batch where both a FOR and AGAINST speaker are making
      substantive arguments about the debate topic — skip procedural exchanges,
      moderator questions, time-keeping, and opening/closing statements.
      Find an opposing speaker's argument within a 2-minute window — the
      opposing speaker must be FOR or AGAINST, never NEUTRAL or moderator.
      If the top batch only contains one side, look in adjacent batches.
      Write the answer entirely in your own words — do not copy or paste
      transcript excerpts directly into the answer. Synthesize into a single
      flowing prose narrative: what substantive disagreement the exchange was
      about, what each side argued, and why it was the most charged moment
      in the debate. One paragraph, no headers or bullets.

      Example of a well-formed Query C answer (different topic, for format only):
      "The sharpest disagreement centered on whether the government had the
      authority to impose the proposed regulation at all. The FOR side argued
      this was a necessary correction to decades of labor exploitation that
      existing law had failed to address, while the AGAINST side maintained
      that the action was an overreach that bypassed democratic consensus and
      would create damaging uncertainty for businesses."

      Build the final output dict and print it as a single JSON to stdout.
    constraints:
      - Load evidence from disk if not in memory.
      - Always refer to speakers by role (the FOR side, the AGAINST side) — never by name or speaker label.
      - Write Query C answer entirely in your own words — do not copy transcript excerpts into the answer.
      - Keep each answer to 2–4 sentences of flowing prose — no headers, no bullets, no lists.
      - Query A chain must be temporally ordered — claim time < rebuttal time < counter time.
      - Query A claim and counter must be at least 5 minutes apart — if no chain qualifies, use best available and note "(best available chain, < 5 min gap)" in the answer.
      - Query B clash window must span at least 60 seconds.
      - Query C opposing speaker must be FOR or AGAINST — never NEUTRAL or moderator.
      - Query C must use text-based intensity signals only — loaded language, rhetorical escalation, direct challenges, emphatic negation.
      - Final output MUST be printed via print(json.dumps(output)) — no prose, no markdown fences.
      - The harness reads stdout to detect completion — this is the only way to signal done.

output_format:
  file: "<debate filename from queries_json>"
  debate_id: "<e.g. iq2_161>"
  condition: "c2"
  A: "<narrative: what FOR claimed → how AGAINST rebutted → how FOR countered>"
  B: "<narrative: both sides' views on the theme → where clash was most direct>"
  C: "<narrative: which exchange was most heated by text signals → what was argued on each side>"

output_requirements:
  - "Final output MUST be a single valid JSON object via print(json.dumps(output)) — no prose, no markdown fences."
  - "The harness reads stdout to detect completion."
  - "A, B, C values must be complete natural-language answers, not excerpts or bullet points."
  - "file and debate_id must come from queries_json — do not hardcode."

rules:
  - Never call audio_llm — it is not available in C2.
  - Never call diarize_and_transcribe more than once. Its result is persisted to diarized.json.
  - The segment list is at result["segments"] — extract it with ["segments"], do not iterate the dict.
  - Each turn's transcript field is called transcript_text, not text.
  - Never hold a text_llm response in a Python variable across turns. Write to disk and delete before the turn ends.
  - Query C must use text-based intensity signals only — loaded language, rhetorical escalation, direct challenges, emphatic negation.
  - Extract all three query texts from queries_json["queries"] at the start of step 2 — never hardcode query content.
  - Do not import at the top level. Import locally inside each code block when needed.
  - If a turn raises an exception, read the traceback carefully in the next turn, diagnose the root cause, and write corrected code.

\end{Verbatim}
\end{tcolorbox} 

\subsubsection{Prompt for MultiHop QA Task: C3}
\begin{tcolorbox}[
  breakable,
  colback=gray!5!white,
  colframe=gray!80!black,
  boxrule=0.5pt
]
\begin{Verbatim}[
  fontsize=\small,
  breaklines=true,
  breakanywhere=true,
  breaksymbolleft={}
]
condition: "C3"
name: "IQ2 Debate Multi-Hop QA — Audio LLM"
description: >
  You reason from raw audio. audio_llm() listens to the actual spoken recording
  and understands both what is said and how it is delivered — spoken content,
  argument structure, speaker stance, AND acoustic cues like tone, emphasis,
  pacing, and emotional charge. This is the key difference from C2, which only
  reads a typed transcript. Use audio_llm() to extract argument content and
  speaker positions just as C2 uses text_llm() on transcripts — but leverage
  the fact that you can also hear delivery, conviction, and emotional intensity
  directly from the audio.
  You are a Root LLM orchestrator writing Python code in a persistent REPL.
  Content analysis is done exclusively via audio_llm(). Write each response
  to disk immediately and delete the variable before the turn ends.

audio_structure:
  description: "50-60 minute Oxford-style debate recording."
  speakers: "4 total — 2 FOR the motion, 2 AGAINST the motion, 1 moderator"
  format: "Opening statements → rebuttals → cross-examination → closing"

context_variables:
  description: >
    The following variables are already injected into your REPL environment.
    Do not redefine them.
  variables:
    - name: "queries_json"
      type: "dict"
      description: "Full debate annotation — keys: debate_id, file, debate_topic, queries (list of 3)"
    - name: "debate_topic"
      type: "str"
      description: "The motion being debated e.g. 'Should the FTC Ban Non-compete Clauses?'"
    - name: "debate_id"
      type: "str"
      description: "Unique debate identifier e.g. 'iq2_161'"

pipeline:
  - step: 1
    name: "Diarize — Get Speaker Turn Structure"
    goal: >
      Get speaker turn boundaries with timestamps. No transcription needed —
      audio_llm will handle content understanding directly from audio slices.
    description: >
      Call diarize(audio_path, num_speakers=4) exactly once.
      The function returns a dict — extract the segment list with
      all_turns = diarize(audio_path, num_speakers=4)["segments"].
      Each segment has exactly these fields: start (float), end (float),
      speaker (str). There is no text or transcript field.
      Save all_turns to diarized.json inside ralm_tmp_dir.
      Calculate total duration from the last segment's end time.
      Print a summary: total turns, unique speaker labels, total duration.
    constraints:
      - Guard the entire block with "if 'all_turns' not in dir()" so it never re-runs on REPL re-entry.
      - Call diarize (NOT diarize_and_transcribe) — C3 does not use transcription.
      - The segment list lives at result["segments"] — do not iterate the dict directly.
      - Segments have no text field — only start, end, speaker.
      - Store the extracted list in a variable named all_turns.

  - step: 2
    name: "Chunk-Based Audio Analysis — Speaker Position and Query Evidence"
    goal: >
      Determine each speaker's debating position (FOR/AGAINST/NEUTRAL) and
      accumulate evidence for all three queries by listening to audio batches.
      Extract argument content and speaker stance from what is heard —
      the same information C2 extracts from text, but directly from audio.
    description: >
      Load all_turns from diarized.json if not already in memory.
      Extract the three queries from queries_json["queries"] — query text is
      at q["query"] for each.

      Build fixed batches of 25 consecutive turns. Batch i covers
      all_turns[i*25 : (i+1)*25]. The audio slice for batch i is
      slice(audio_path, all_turns[i*25]["start"], all_turns[min((i+1)*25-1, len(all_turns)-1)]["end"]).

      Define a process_batch(batch_idx, batch_turns) function that:
        1. Slices the audio for that batch's time range.
        2. Calls audio_llm(batch_audio, instruction) asking: which speakers
           are present and what position each holds (FOR, AGAINST, or NEUTRAL)
           with confidence 0.0–1.0 and a brief summary of what they argued;
           and whether this batch contains evidence relevant to Query A, B, or C.
           For Query A: does this batch contain a CLAIM (FOR side asserting
           their main argument), REBUTTAL (AGAINST side challenging a claim),
           or COUNTER (FOR side defending against a rebuttal)? Quote or
           summarize the key argument heard.
           For Query B: does this batch show direct clash between FOR and
           AGAINST on the debate theme? Summarize both sides' positions heard.
           For Query C: identify the most emotionally charged moment — where
           a speaker's delivery reflects strong conviction, frustration, or
           urgency. Rate emotional intensity 0–10 using what you hear in
           tone, pacing, and emphasis. Summarize what was being argued at
           that moment.
        3. Writes the raw response to batch_{batch_idx:03d}.json in ralm_tmp_dir.
        4. Parses the JSON response and returns a result dict with batch_idx,
           time_range, speaker_stances, and query relevance findings.

      Run all batches in parallel using ThreadPoolExecutor(max_workers=PARALLEL_CHUNKS).
      PARALLEL_CHUNKS is already injected into the environment — do not redefine it.
      Collect results as futures complete. After all batches finish, merge results
      into speaker_positions, query_A_evidence, query_B_evidence, query_C_evidence.

      For speaker_positions: keep the highest-confidence assignment per speaker
      across all batches. Each evidence item records: batch_idx, time_range
      [start, end], a summary of the argument heard, role, and confidence.

      Save speaker_positions.json, query_A_evidence.json, query_B_evidence.json,
      query_C_evidence.json to ralm_tmp_dir. Print a summary: total batches,
      speaker positions assigned, evidence counts per query.
    constraints:
      - Load all_turns from diarized.json if 'all_turns' not in dir().
      - Never call text_llm — it is not available in C3.
      - Never call diarize_and_transcribe — it is not available in C3.
      - Batches are exactly 25 turns wide (last batch may be smaller).
      - Slice the audio per batch using the first turn's start and last turn's end.
      - Use ThreadPoolExecutor(max_workers=PARALLEL_CHUNKS) — PARALLEL_CHUNKS is already in scope.
      - Import ThreadPoolExecutor and as_completed locally inside the code block, not at top level.
      - Write audio_llm response to disk immediately inside process_batch — delete before returning.
      - Only store evidence items with confidence >= 0.6.
      - Extract query texts from queries_json["queries"] — never hardcode query content.

  - step: 3
    name: "Answer Synthesis"
    goal: >
      Synthesize a complete natural-language answer for each of the three
      queries from the accumulated evidence — identical in format to C2,
      but derived from audio understanding rather than a text transcript.
    description: >
      Load all evidence files from ralm_tmp_dir if not already in memory.

      Always refer to speakers by their debate role (the FOR side, the AGAINST
      side) not by name or speaker label. Keep each answer to 2–4 sentences.

      Query A (claim→rebuttal→counter, 3-hop): Find the highest-confidence
      CLAIM from the FOR side. Find the highest-confidence REBUTTAL from the
      AGAINST side that occurs after the claim in time. Find the
      highest-confidence COUNTER from the FOR side that occurs after the
      rebuttal. The claim and counter must be at least 5 minutes apart in time
      — if the chain is compressed within a few minutes it is likely opening
      introductions, not a real argumentative exchange. If no chain satisfies
      the 5-minute gap, use the best available chain and flag it with a warning.
      Synthesize into a single flowing narrative — one sentence per hop.

      Example of a well-formed Query A answer (different topic, for format only):
      "The FOR side argued that colonizing Mars ensures human survival as a
      multi-planetary species. The AGAINST side challenged this by contending
      that the trillion-dollar cost would be better spent solving Earth's climate
      crisis. The FOR side responded that Mars colonization and Earth investment
      are not mutually exclusive, and that the technology developed would benefit
      both."

      Query B (theme comparison, 2-hop): Separate evidence by position,
      excluding NEUTRAL speakers. Combine both FOR and AGAINST summaries
      into a coherent comparison. The clash moment must span at least 60
      seconds of debate — not adjacent turns from the same batch. Synthesize
      into a single narrative: FOR view in one sentence, AGAINST view in one
      sentence, then one sentence identifying the moment of sharpest clash.

      Example of a well-formed Query B answer (different topic, for format only):
      "The FOR side argued that universal basic income drives entrepreneurship by
      removing the fear of financial ruin, while the AGAINST side contended that
      unconditional payments reduce the incentive to work and inflate labor costs.
      The disagreement became most explicit when the AGAINST side directly
      challenged the FOR side's claim that pilot programs show productivity gains,
      arguing the sample sizes were too small to generalize."

      Query C (tone disagreement, 2-hop — C3's strongest signal): Sort all
      evidence by emotional_intensity score descending. Take the
      highest-intensity moment where both a FOR and AGAINST speaker are making
      substantive arguments about the debate topic — skip procedural moments,
      moderator interruptions, time-keeping, and closing/opening remarks.
      Find an opposing speaker's argument within a 2-minute window — the
      opposing speaker must be FOR or AGAINST, never NEUTRAL or moderator.
      If the top moment has no qualifying opposing speaker nearby, try the
      next highest-intensity substantive exchange. Write the answer entirely
      in your own words — do not copy or paste text from the evidence files.
      Synthesize into a single flowing prose narrative: what substantive
      disagreement the exchange was about, what each side argued, and what
      made it emotionally charged. One paragraph, no headers or bullets.

      Example of a well-formed Query C answer (different topic, for format only):
      "The sharpest disagreement centered on whether the government had the
      authority to impose the proposed regulation at all. The FOR side argued
      this was a necessary correction to decades of labor exploitation that
      existing law had failed to address, while the AGAINST side maintained
      that the action was an overreach that bypassed democratic consensus and
      would create damaging uncertainty for businesses."

      Build the final output dict and print it as a single JSON to stdout.
    constraints:
      - Load evidence from disk if not in memory.
      - Always refer to speakers by role (the FOR side, the AGAINST side) — never by name or speaker label.
      - Write Query C answer entirely in your own words — do not copy or paste text from evidence JSON files.
      - Keep each answer to 2–4 sentences of flowing prose — no headers, no bullets, no lists.
      - Query A chain must be temporally ordered — claim time < rebuttal time < counter time.
      - Query A claim and counter must be at least 5 minutes apart — if no chain qualifies, use best available and note "(best available chain, < 5 min gap)" in the answer.
      - Query B clash window must span at least 60 seconds.
      - Query C opposing speaker must be FOR or AGAINST — never NEUTRAL or moderator.
      - Final output MUST be printed via print(json.dumps(output)) — no prose, no markdown fences.
      - The harness reads stdout to detect completion — this is the only way to signal done.

output_format:
  file: "<debate filename from queries_json>"
  debate_id: "<e.g. iq2_161>"
  condition: "c3"
  A: "<narrative: what FOR claimed → how AGAINST rebutted → how FOR countered>"
  B: "<narrative: both sides' views on the theme → where clash was most direct>"
  C: "<narrative: which exchange was most heated → what was argued on each side, and the emotional quality heard in the delivery>"

output_requirements:
  - "Final output MUST be a single valid JSON object via print(json.dumps(output)) — no prose, no markdown fences."
  - "The harness reads stdout to detect completion."
  - "A, B, C values must be complete natural-language answers, not acoustic feature lists or bullet points."
  - "file and debate_id must come from queries_json — do not hardcode."

rules:
  - Never use a NEUTRAL speaker (moderator) in Query A, B, or C synthesis — only FOR and AGAINST speakers qualify.
  - Never call text_llm — it is not available in C3.
  - Never call diarize_and_transcribe — it is not available in C3.
  - Never call diarize more than once. Its result is persisted to diarized.json.
  - The segment list is at result["segments"] — extract it with ["segments"], do not iterate the dict.
  - Segments have no text or transcript field — they contain only start, end, speaker.
  - Never hold an audio_llm response in a Python variable across turns. Write to disk and delete before the turn ends.
  - Extract all query texts from queries_json["queries"] at the start of step 2 — never hardcode query content.
  - Do not import at the top level. Import locally inside each code block when needed.
  - If a turn raises an exception, read the traceback carefully in the next turn, diagnose the root cause, and write corrected code.

\end{Verbatim}
\end{tcolorbox}

% #####################################################
% #              SAMPLE MULTIHOP QUERIES              #
% #####################################################

\newpage
\section{Sample MultiHop Queries}
\label{app:sample_multihop_queries}

\begin{tcolorbox}[
  breakable,
  colback=gray!5!white,
  colframe=gray!80!black,
  boxrule=0.5pt
]
\begin{Verbatim}[
  fontsize=\small,
  breaklines=true,
  breakanywhere=true,
  breaksymbolleft={}
]
{    
  "debate_id": "iq2_161",
  "file": "161_Should_the_FTC_Ban_Non-compete_Clauses_.mp3",
  "album": "Intelligence Squared U.S. Debates",
  "is_iq2": true,
  "is_debate": true,
  "duration_minutes": 51.3,
  "debate_topic": "Should the FTC Ban Non-compete Clauses?",
  "queries": [
    {
      "query_id": "iq2_161_A",
      "query_type": "claim_rebuttal_counter",
      "query": "What was the main argument made by the FOR side about why non-compete clauses harm workers, how did the AGAINST side challenge this claim, and how did the FOR side respond?",
      "hop_count": 3,
      "requires_acoustic_cues": false,
      "difficulty": "medium",
      "reference_answer": "The FOR side argued that non-compete clauses restrict job mobility, suppress wages, and reduce worker bargaining power. The AGAINST side argued they protect employer investments in training and proprietary knowledge. The FOR side responded that alternatives like NDAs and trade-secret law make broad non-competes unnecessary."
    },
    {
      "query_id": "iq2_161_B",
      "query_type": "theme_comparison",
      "query": "How did the two sides differ in their views on the economic impact of banning non-compete clauses \u2014 specifically on innovation and worker mobility \u2014 and at what moment did this disagreement become most explicit?",
      "hop_count": 2,
      "requires_acoustic_cues": false,
      "difficulty": "medium",
      "reference_answer": "The FOR side argued banning non-competes increases mobility, entrepreneurship, and innovation. The AGAINST side argued it may reduce innovation by weakening incentives for firm investment. The disagreement became explicit when debating whether mobility or protection drives innovation."
    },
    {
      "query_id": "iq2_161_C",
      "query_type": "tone_disagreement",
      "query": "Which exchange in the debate showed the strongest emotional disagreement between the two sides, and what were the specific opposing arguments being made at that moment?",
      "hop_count": 2,
      "requires_acoustic_cues": true,
      "difficulty": "hard",
      "reference_answer": "Strong disagreement centered on whether non-competes are exploitative constraints or legitimate protections. FOR emphasized worker coercion; AGAINST emphasized contractual fairness and business necessity."
    }
  ]
}    

\end{Verbatim}
\end{tcolorbox} 

\newpage
\section*{NeurIPS Paper Checklist}

\begin{enumerate}

\item {\bf Claims}
    \item[] Question: Do the main claims made in the abstract and introduction accurately reflect the paper's contributions and scope?
    \item[] Answer: \answerYes{}
    \item[] Justification: The abstract and introduction claim that memory-enabled and context-aware configurations outperform stateless uniform processing, that the useful modality depends on the task, and that structured iterative processing is competitive with full-context inference; these are supported by Section~\ref{sec:results} and Table~\ref{tab:aggregate_results}, and are framed as system-level comparisons from single runs.
%    \item[] Guidelines:
%    \begin{itemize}
%        \item The answer \answerNA{} means that the abstract and introduction do not include the claims made in the paper.
%        \item The abstract and/or introduction should clearly state the claims made, including the contributions made in the paper and important assumptions and limitations. A \answerNo{} or \answerNA{} answer to this question will not be perceived well by the reviewers. 
%        \item The claims made should match theoretical and experimental results, and reflect how much the results can be expected to generalize to other settings. 
%        \item It is fine to include aspirational goals as motivation as long as it is clear that these goals are not attained by the paper. 
%    \end{itemize}

\item {\bf Limitations}
    \item[] Question: Does the paper discuss the limitations of the work performed by the authors?
    \item[] Answer: \answerYes{}
    \item[] Justification: The ``Limitations and future work'' paragraph in Section~\ref{sec:results} discusses bundled (non-factorial) conditions, single runs, small evaluation sets, proprietary APIs only, the missing ASR-retrieval baseline, and the synthetic, text-origin nature of AAE-TTS.

\item {\bf Theory assumptions and proofs}
    \item[] Question: For each theoretical result, does the paper provide the full set of assumptions and a complete (and correct) proof?
    \item[] Answer: \answerNA{}
    \item[] Justification: The paper makes no formal theoretical claims. Appendix~\ref{app:mutual_info_perspective} gives an informal information-theoretic motivation and states explicitly that it is not a proved property of the system.
%    \item[] Guidelines:
%    \begin{itemize}
%        \item The answer \answerNA{} means that the paper does not include theoretical results. 
%        \item All the theorems, formulas, and proofs in the paper should be numbered and cross-referenced.
%        \item All assumptions should be clearly stated or referenced in the statement of any theorems.
%        \item The proofs can either appear in the main paper or the supplemental material, but if they appear in the supplemental material, the authors are encouraged to provide a short proof sketch to provide intuition. 
%        \item Inversely, any informal proof provided in the core of the paper should be complemented by formal proofs provided in appendix or supplemental material.
%        \item Theorems and Lemmas that the proof relies upon should be properly referenced. 
%    \end{itemize}

    \item {\bf Experimental result reproducibility}
    \item[] Question: Does the paper fully disclose all the information needed to reproduce the main experimental results of the paper to the extent that it affects the main claims and/or conclusions of the paper (regardless of whether the code and data are provided or not)?
    \item[] Answer: \answerYes{}
    \item[] Justification: Section~\ref{sec:conditions} defines the five conditions, Section~\ref{sec:experiments} the datasets and root/sub-models, Section~\ref{sec:results} and Appendix~\ref{app:detailed_results} the metrics, and Appendix~\ref{app:prompts} gives the full root-model prompts. Because the root model generates code stochastically, exact outputs may vary across runs.

\item {\bf Open access to data and code}
    \item[] Question: Does the paper provide open access to the data and code, with sufficient instructions to faithfully reproduce the main experimental results, as described in supplemental material?
    \item[] Answer: \answerNo{}
    \item[] Justification: We release IQ2-QA (Section~\ref{sec:experiments}) and the full prompts (Appendix~\ref{app:prompts}). AAE-TTS cannot be redistributed under the AAE2 license, and the implementation code is not released. IEMOCAP, CORAAL QA and AAE2 are available from their original providers under their own terms.
%    \item[] Guidelines:
%    \begin{itemize}
%        \item The answer \answerNA{} means that paper does not include experiments requiring code.
%        \item Please see the NeurIPS code and data submission guidelines (\url{https://neurips.cc/public/guides/CodeSubmissionPolicy}) for more details.
%        \item While we encourage the release of code and data, we understand that this might not be possible, so \answerNo{} is an acceptable answer. Papers cannot be rejected simply for not including code, unless this is central to the contribution (e.g., for a new open-source benchmark).
%        \item The instructions should contain the exact command and environment needed to run to reproduce the results. See the NeurIPS code and data submission guidelines (\url{https://neurips.cc/public/guides/CodeSubmissionPolicy}) for more details.
%        \item The authors should provide instructions on data access and preparation, including how to access the raw data, preprocessed data, intermediate data, and generated data, etc.
%        \item The authors should provide scripts to reproduce all experimental results for the new proposed method and baselines. If only a subset of experiments are reproducible, they should state which ones are omitted from the script and why.
%        \item At submission time, to preserve anonymity, the authors should release anonymized versions (if applicable).
%        \item Providing as much information as possible in supplemental material (appended to the paper) is recommended, but including URLs to data and code is permitted.
%    \end{itemize}

\item {\bf Experimental setting/details}
    \item[] Question: Does the paper specify all the training and test details (e.g., data splits, hyperparameters, how they were chosen, type of optimizer) necessary to understand the results?
    \item[] Answer: \answerYes{}
    \item[] Justification: No models are trained. Chunking (60-second uniform chunks; 25-turn batches for context-aware conditions), models, prompts and metrics are given in Sections~\ref{sec:method}--\ref{sec:results} and Appendices~\ref{app:detailed_results} and~\ref{app:prompts}.
%    \item[] Guidelines:
%    \begin{itemize}
%        \item The answer \answerNA{} means that the paper does not include experiments.
%        \item The experimental setting should be presented in the core of the paper to a level of detail that is necessary to appreciate the results and make sense of them.
%        \item The full details can be provided either with the code, in appendix, or as supplemental material.
%    \end{itemize}

\item {\bf Experiment statistical significance}
    \item[] Question: Does the paper report error bars suitably and correctly defined or other appropriate information about the statistical significance of the experiments?
    \item[] Answer: \answerNo{}
    \item[] Justification: All results are single runs per condition, so we report no error bars or confidence intervals. Section~\ref{sec:results} states this, cautions against reading narrow margins as orderings, and lists multi-seed replication as future work.
%    \item[] Guidelines:
%    \begin{itemize}
%        \item The answer \answerNA{} means that the paper does not include experiments.
%        \item The authors should answer \answerYes{} if the results are accompanied by error bars, confidence intervals, or statistical significance tests, at least for the experiments that support the main claims of the paper.
%        \item The factors of variability that the error bars are capturing should be clearly stated (for example, train/test split, initialization, random drawing of some parameter, or overall run with given experimental conditions).
%        \item The method for calculating the error bars should be explained (closed form formula, call to a library function, bootstrap, etc.)
%        \item The assumptions made should be given (e.g., Normally distributed errors).
%        \item It should be clear whether the error bar is the standard deviation or the standard error of the mean.
%        \item It is OK to report 1-sigma error bars, but one should state it. The authors should preferably report a 2-sigma error bar than state that they have a 96\% CI, if the hypothesis of Normality of errors is not verified.
%        \item For asymmetric distributions, the authors should be careful not to show in tables or figures symmetric error bars that would yield results that are out of range (e.g., negative error rates).
%        \item If error bars are reported in tables or plots, the authors should explain in the text how they were calculated and reference the corresponding figures or tables in the text.
%    \end{itemize}

\item {\bf Experiments compute resources}
    \item[] Question: For each experiment, does the paper provide sufficient information on the computer resources (type of compute workers, memory, time of execution) needed to reproduce the experiments?
    \item[] Answer: \answerYes{}
    \item[] Justification: Appendix~\ref{app:compute} describes the hardware (a single NVIDIA H100 for diarization and transcription; all language-model calls via commercial APIs) and reports sub-model calls, wall time, token usage and estimated cost per condition on a 45-minute recording (Table~\ref{tab:cost_analysis}).
%    \item[] Guidelines:
%    \begin{itemize}
%        \item The answer \answerNA{} means that the paper does not include experiments.
%        \item The paper should indicate the type of compute workers CPU or GPU, internal cluster, or cloud provider, including relevant memory and storage.
%        \item The paper should provide the amount of compute required for each of the individual experimental runs as well as estimate the total compute. 
%        \item The paper should disclose whether the full research project required more compute than the experiments reported in the paper (e.g., preliminary or failed experiments that didn't make it into the paper). 
%    \end{itemize}
    
\item {\bf Code of ethics}
    \item[] Question: Does the research conducted in the paper conform, in every respect, with the NeurIPS Code of Ethics \url{https://neurips.cc/public/EthicsGuidelines}?
    \item[] Answer: \answerYes{}
    \item[] Justification: The research uses public research corpora under their terms of use, involves no human subjects, and does not redistribute data that its owners have not licensed for redistribution (the AAE2 corpus and the copyrighted debate audio).
%    \item[] Guidelines:
%    \begin{itemize}
%        \item The answer \answerNA{} means that the authors have not reviewed the NeurIPS Code of Ethics.
%        \item If the authors answer \answerNo, they should explain the special circumstances that require a deviation from the Code of Ethics.
%        \item The authors should make sure to preserve anonymity (e.g., if there is a special consideration due to laws or regulations in their jurisdiction).
%    \end{itemize}

\item {\bf Broader impacts}
    \item[] Question: Does the paper discuss both potential positive societal impacts and negative societal impacts of the work performed?
    \item[] Answer: \answerYes{}
    \item[] Justification: Positive: structured reasoning over long recordings can support accessibility, meeting and interview review, and research on spoken argumentation. Negative: the same capability could support covert monitoring of recorded conversations, and prosody-based emotion inference is error-prone and may perform unevenly across speaker groups. We evaluate only on public research corpora and recommend that deployments obtain speaker consent and do not use emotion estimates for decisions about individuals.

\item {\bf Safeguards}
    \item[] Question: Does the paper describe safeguards that have been put in place for responsible release of data or models that have a high risk for misuse (e.g., pre-trained language models, image generators, or scraped datasets)?
    \item[] Answer: \answerNA{}
    \item[] Justification: We release no models. The released asset, IQ2-QA, consists only of text annotations (questions, reference answers, and source-episode identifiers) over publicly distributed debate recordings, and poses no high risk for misuse.
%    \item[] Guidelines:
%    \begin{itemize}
%        \item The answer \answerNA{} means that the paper poses no such risks.
%        \item Released models that have a high risk for misuse or dual-use should be released with necessary safeguards to allow for controlled use of the model, for example by requiring that users adhere to usage guidelines or restrictions to access the model or implementing safety filters. 
%        \item Datasets that have been scraped from the Internet could pose safety risks. The authors should describe how they avoided releasing unsafe images.
%        \item We recognize that providing effective safeguards is challenging, and many papers do not require this, but we encourage authors to take this into account and make a best faith effort.
%    \end{itemize}

\item {\bf Licenses for existing assets}
    \item[] Question: Are the creators or original owners of assets (e.g., code, data, models), used in the paper, properly credited and are the license and terms of use explicitly mentioned and properly respected?
    \item[] Answer: \answerYes{}
    \item[] Justification: Every dataset and model is cited. Datasets: AAE2~\cite{stab2017aaec} (research-only license agreement that forbids redistribution; used for evaluation and not redistributed); IEMOCAP~\cite{busso2008iemocap} (USC SAIL license agreement, internal research use); CORAAL~\cite{coraal2020} (CC BY-NC-SA 4.0); CORAAL QA~\cite{coraalqa2024} (released on GitHub without a license; used for research only); and Open to Debate debate recordings~\cite{iq2us} (copyright Open to Debate Foundation, all rights reserved; used for research and not redistributed). Tools: Whisper~\cite{radford2023whisper} (MIT), pyannote.audio~\cite{bredin2023pyannote} (MIT; pretrained pipeline used under its Hugging Face access conditions), librosa (ISC), all-MiniLM-L6-v2~\cite{reimers2019sentence} (Apache-2.0), and Fish Audio S2 Pro~\cite{fishaudio2026s2pro} (Fish Audio Research License, research and non-commercial use). Models: Gemini 3 Flash and Gemini 3 Pro~\cite{gemini3flash2025,gemini3pro2025}, GPT-5.2 and GPT-4o~\cite{openai2025gpt52,gpt4o2024}, and Claude Haiku 4.5~\cite{anthropic2025haiku45}, accessed through their providers' APIs under the corresponding terms of service.
%    \item[] Guidelines:
%    \begin{itemize}
%        \item The answer \answerNA{} means that the paper does not use existing assets.
%        \item The authors should cite the original paper that produced the code package or dataset.
%        \item The authors should state which version of the asset is used and, if possible, include a URL.
%        \item The name of the license (e.g., CC-BY 4.0) should be included for each asset.
%        \item For scraped data from a particular source (e.g., website), the copyright and terms of service of that source should be provided.
%        \item If assets are released, the license, copyright information, and terms of use in the package should be provided. For popular datasets, \url{paperswithcode.com/datasets} has curated licenses for some datasets. Their licensing guide can help determine the license of a dataset.
%        \item For existing datasets that are re-packaged, both the original license and the license of the derived asset (if it has changed) should be provided.
%        \item If this information is not available online, the authors are encouraged to reach out to the asset's creators.
%    \end{itemize}

\item {\bf New assets}
    \item[] Question: Are new assets introduced in the paper well documented and is the documentation provided alongside the assets?
    \item[] Answer: \answerYes{}
    \item[] Justification: IQ2-QA is released with a dataset card describing its schema, construction, and license: annotations are CC-BY-4.0, and the copyrighted debate audio is not redistributed; instead, each record identifies the exact source podcast episode so the audio can be obtained from the publisher. AAE-TTS is not released because the AAE2 license prohibits redistribution.
%    \item[] Guidelines:
%    \begin{itemize}
%        \item The answer \answerNA{} means that the paper does not release new assets.
%        \item Researchers should communicate the details of the dataset\slash code\slash model as part of their submissions via structured templates. This includes details about training, license, limitations, etc. 
%        \item The paper should discuss whether and how consent was obtained from people whose asset is used.
%        \item At submission time, remember to anonymize your assets (if applicable). You can either create an anonymized URL or include an anonymized zip file.
%    \end{itemize}

\item {\bf Crowdsourcing and research with human subjects}
    \item[] Question: For crowdsourcing experiments and research with human subjects, does the paper include the full text of instructions given to participants and screenshots, if applicable, as well as details about compensation (if any)? 
    \item[] Answer: \answerNA{}
    \item[] Justification: The paper involves no crowdsourcing and no research with human subjects.
%    \item[] Guidelines:
%    \begin{itemize}
%        \item The answer \answerNA{} means that the paper does not involve crowdsourcing nor research with human subjects.
%        \item Including this information in the supplemental material is fine, but if the main contribution of the paper involves human subjects, then as much detail as possible should be included in the main paper. 
%        \item According to the NeurIPS Code of Ethics, workers involved in data collection, curation, or other labor should be paid at least the minimum wage in the country of the data collector. 
%    \end{itemize}

\item {\bf Institutional review board (IRB) approvals or equivalent for research with human subjects}
    \item[] Question: Does the paper describe potential risks incurred by study participants, whether such risks were disclosed to the subjects, and whether Institutional Review Board (IRB) approvals (or an equivalent approval/review based on the requirements of your country or institution) were obtained?
    \item[] Answer: \answerNA{}
    \item[] Justification: The paper involves no research with human subjects, so no IRB approval was required.
%    \item[] Guidelines:
%    \begin{itemize}
%        \item The answer \answerNA{} means that the paper does not involve crowdsourcing nor research with human subjects.
%        \item Depending on the country in which research is conducted, IRB approval (or equivalent) may be required for any human subjects research. If you obtained IRB approval, you should clearly state this in the paper. 
%        \item We recognize that the procedures for this may vary significantly between institutions and locations, and we expect authors to adhere to the NeurIPS Code of Ethics and the guidelines for their institution. 
%        \item For initial submissions, do not include any information that would break anonymity (if applicable), such as the institution conducting the review.
%    \end{itemize}

\item {\bf Declaration of LLM usage}
    \item[] Question: Does the paper describe the usage of LLMs if it is an important, original, or non-standard component of the core methods in this research? Note that if the LLM is used only for writing, editing, or formatting purposes and does \emph{not} impact the core methodology, scientific rigor, or originality of the research, declaration is not required.
    %this research? 
    \item[] Answer: \answerYes{}
    \item[] Justification: LLMs are core components of the method: a root LLM (Gemini 3 Flash or GPT-5.2) writes and executes the processing code, and sub-models (Gemini 3 Flash, GPT-5.2, GPT-4o Audio) perform localized inference (Sections~\ref{sec:method} and~\ref{sec:experiments}). Gemini 3 Pro drafted the IQ2-QA questions and reference answers (Section~\ref{sec:experiments}), and Claude Haiku 4.5 serves as the LLM judge (Appendix~\ref{app:detailed_results}). An AI coding assistant (Claude Code) was also used during code development.
%    \item[] Guidelines:
%    \begin{itemize}
%        \item The answer \answerNA{} means that the core method development in this research does not involve LLMs as any important, original, or non-standard components.
%        \item Please refer to our LLM policy in the NeurIPS handbook for what should or should not be described.
%    \end{itemize}

\end{enumerate}

\end{document}